\documentclass[final,3p,times,twocolumn,nonatbib]{elsarticle}
\usepackage[utf8]{inputenc}
\usepackage[british]{babel}
\usepackage{csquotes}
\usepackage[backend=biber,style=apa]{biblatex}
\DeclareLanguageMapping{british}{british-apa}
\usepackage[T1]{fontenc}
\usepackage[utf8]{inputenc}
\usepackage{textcomp}
\usepackage{newtxtext,newtxmath}
\usepackage{graphicx,booktabs,array,tabularx,longtable,rotating}
\usepackage{microtype}
\usepackage{xurl}
\usepackage[dvipsnames]{xcolor}
\usepackage[colorlinks=true,linkcolor=MidnightBlue,citecolor=MidnightBlue,urlcolor=MidnightBlue,breaklinks=true]{hyperref}
\usepackage{caption}
\DeclareUnicodeCharacter{2212}{\ensuremath{-}}
\DeclareUnicodeCharacter{03C1}{\ensuremath{\rho}}
\DeclareUnicodeCharacter{0394}{\ensuremath{\Delta}}
\DeclareUnicodeCharacter{03B2}{\ensuremath{\beta}}
\DeclareUnicodeCharacter{00B2}{\textsuperscript{2}}
\DeclareUnicodeCharacter{00D7}{\ensuremath{\times}}
\DeclareUnicodeCharacter{2248}{\ensuremath{\approx}}
\DeclareUnicodeCharacter{2264}{\ensuremath{\leq}}
\DeclareUnicodeCharacter{2265}{\ensuremath{\geq}}
\DeclareUnicodeCharacter{00B0}{\textdegree}
\DeclareUnicodeCharacter{2010}{-}
\DeclareUnicodeCharacter{2076}{\textsuperscript{6}}
\DeclareUnicodeCharacter{00B1}{\ensuremath{\pm}}
\DeclareUnicodeCharacter{2020}{\textdagger}
\DeclareUnicodeCharacter{03B1}{\ensuremath{\alpha}}
\DeclareUnicodeCharacter{03B7}{\ensuremath{\eta}}
\DeclareUnicodeCharacter{03C7}{\ensuremath{\chi}}
\DeclareUnicodeCharacter{2192}{\ensuremath{\rightarrow}}
\DeclareUnicodeCharacter{2011}{-}
\newcommand{\docxellipsis}{.\kern\fontdimen3\font.\kern\fontdimen3\font.}
\newcolumntype{L}[1]{>{\raggedright\arraybackslash}p{#1}}
\newcolumntype{Y}{>{\raggedright\arraybackslash}X}
\DisableLigatures[i]{encoding = T1}
\usepackage{flushend}
\journal{Preprint}
\makeatletter
\def\ps@pprintTitle{\let\@oddhead\@empty\let\@evenhead\@empty\def\@oddfoot{\footnotesize\itshape Preprint\hfill 6 December 2026}\let\@evenfoot\@oddfoot}
\makeatother
\hypersetup{pdftitle={The Humanness Premium: How Anthropomorphism and Information Accuracy Shape Trust, Credibility and Visual Attention Towards an AI-Generated News Anchor},pdfauthor={Aikaterini Salpa; Konstantina Michail; Eleni Konsolaki; Panagiotis Kourtesis},pdfsubject={Preprint},pdfkeywords={anthropomorphism, AI news anchor, generative video, trust in automation, credibility, health misinformation, webcam eye tracking}}
\begin{document}
\begin{frontmatter}
\title{The Humanness Premium: How Anthropomorphism and Information Accuracy Shape Trust, Credibility and Visual Attention Towards an AI-Generated News Anchor}
\author[aff2]{\href{https://orcid.org/0009-0001-1661-4002}{Aikaterini Salpa}}
\author[aff2]{\href{https://orcid.org/0009-0006-1446-7252}{Konstantina Michail}}
\author[aff2]{\href{https://orcid.org/0000-0001-7248-4989}{Eleni Konsolaki}}
\author[aff1,aff2,aff3]{\href{https://orcid.org/0000-0002-2914-1064}{Panagiotis Kourtesis}\corref{cor1}}
\address[aff1]{Department of Psychology and Department of Informatics and Telecommunications, National and Kapodistrian University of Athens, Athens, Greece}
\address[aff2]{Department of Psychology, The American College of Greece, Athens, Greece}
\address[aff3]{Department of Psychology, University of Edinburgh, Edinburgh, United Kingdom}
\cortext[cor1]{Correspondence: \href{mailto:pkourtesis@psych.uoa.gr}{pkourtesis@psych.uoa.gr}}
\begin{abstract}
AI-generated news anchors can now look and sound human. It is unclear whether a human-like anchor makes viewers trust what it says, even when the information is wrong. In a 3 × 3 within-subjects design, 92 adults watched nine 8-s news clips in which a synthetic anchor (low, medium or high anthropomorphism) delivered a claim about physical activity and mental health that was accurate, hedged or overclaimed. Trust, credibility and perceived anthropomorphism were rated after each clip, and gaze was recorded with webcam eye tracking. Trust and credibility rose from the low to the medium to the high anthropomorphism level, with diminishing returns. Accuracy had smaller effects: the overclaimed claim was rated least credible, whereas the accurate claim was not rated above the hedged claim. The anthropomorphism effects were accounted for by perceived anthropomorphism. Viewers looked longer at the newsroom video wall when the anchor was highly human-like (Holm \textit{p} = .039), whereas dwell on the anchor did not differ after correction. Within participants, attention to the anchor was associated with higher credibility. The overclaimed claim from the high-anthropomorphism anchor was nonetheless rated above the accurate claim from the low-anthropomorphism anchor. Human-like AI anchors therefore need accuracy safeguards.
\end{abstract}
\end{frontmatter}

\section{Introduction}

\subsection{AI News Anchors and Synthetic Presenters}

Broadcasters have begun to present the news with AI-generated anchors, which raises the question of whether audiences trust a source that is not human. Three findings stand out. First, human-likeness raises credibility. The perceived human-likeness of an AI news anchor \parencite{ref13} and the perceived social presence of a synthetic-voice newscaster \parencite{ref40} predicted the credibility of the presenter and of the news. Second, an anchor that looks almost, but not fully, human may fall into the uncanny valley (i.e., a sharp drop in affinity, felt as eeriness, when an artificial agent closely but imperfectly resembles a human; \cite{ref52}). Third, disclosing that the anchor is AI lowers the credibility of both the anchor and the content, especially among viewers with negative attitudes towards AI \parencite{ref35}. Credibility and accuracy may even diverge: a robot newsreader was rated as highly credible, yet only 17.5\% of viewers identified its fabricated story, which is below chance \parencite{ref7}.

In automated journalism, a meta-analysis found no difference between the credibility of automated and human-written news, but readers rated news more favourably when told that a human had written it \parencite{ref23}. The MAIN model explains such source effects through heuristics triggered by interface cues, from the objectivity attributed to machines to the social presence of human-like agents \parencite{ref66}. A human-like AI anchor carries both kinds of cue.

\subsection{Anthropomorphism and Trust in Artificial Agents}

Anthropomorphism is the attribution of human characteristics and a mind to a non-human agent \parencite{ref21}. According to the three-factor theory, cues such as a human voice, motion and appearance make knowledge about humans more accessible \parencite{ref21}, so a photorealistic news presenter should be treated more like a human communicator. Anthropomorphism is also linked to mind perception, which has two dimensions \parencite{ref24}. Agency is the capacity to plan, act and exercise control. Experience is the capacity to feel and to have conscious states. If anthropomorphism works through the impression of a mind, its effects should follow how human the agent is perceived to be. According to the Computers Are Social Actors (CASA) paradigm, people apply social rules to computers, and a human voice and facial features strengthen these responses \parencite{ref54}. Conversely, a mechanical voice reveals that the agent is not human, and the voice quality of a virtual human changes how much it is trusted \parencite{ref12}.

Anthropomorphism generally increases trust. In a meta-analysis, the anthropomorphism of robots, chatbots and other AI was positively related to trust and to the intention to use them \parencite{ref8}, and anthropomorphic design improved human–robot interaction, especially in social settings \parencite{ref59}. Giving an autonomous vehicle a name, a gender and a human voice increased trust in its competence \parencite{ref70}, and more realistic AI avatars in science communication were rated as more trustworthy \parencite{ref3}. Trust in automation and robots also depends on the user, the situation and the performance of the system \parencite{ref29,ref32,ref39,ref60}. Trust in AI can be cognitive, resting on reliability, or emotional, and anthropomorphic cues mainly raise emotional trust \parencite{ref22}.

The uncanny valley offers a competing prediction. A graded account predicts that trust and credibility rise from low to medium to high anthropomorphism. The uncanny valley predicts instead a dip for agents that look almost, but not fully, human \parencite{ref52}. Computer-generated faces with imperfect realism can elicit eeriness \parencite{ref46}, characters rendered between cartoon and photorealism can seem less appealing \parencite{ref50}, and the likeability of real robot faces dipped as they approached human likeness \parencite{ref49}. Meta-analyses show, however, that the shape of the curve depends on the stimuli and the measures \parencite{ref16,ref48}. The medium-anthropomorphism anchor of the present study resembled the high-anthropomorphism anchor but looked computer-generated, so it could reveal such a dip.

\subsection{Does Human-Likeness Make Inaccurate Information More Believable?}

A central concern is that a human-like agent may make inaccurate information easier to accept. Surface cues and realism can raise trust beyond what a system’s capabilities justify \parencite{ref44}, and people followed unreliable AI recommendations even in high-stakes decisions \parencite{ref33}. Video can make a message more believable than text \parencite{ref71}, including false news \parencite{ref26,ref65}. Deepfakes increase uncertainty and, through it, lower trust in news \parencite{ref67}. People detect them poorly \parencite{ref17,ref25} and overestimate their own ability to do so \parencite{ref42}. Belief in misinformation also rests on peripheral cues, such as the attractiveness of the source and the fluency of the message \parencite{ref20}. AI-generated text can disinform more effectively than human-written text \parencite{ref63}, and people judge its origin with flawed heuristics \parencite{ref36}.

Other findings point the other way. Superficial anthropomorphism alone did not improve the calibration of trust, whereas meaningful communication did \parencite{ref10}. Human-like agents can also correct misinformation. A chatbot that combined expertise with anthropomorphic cues made its corrections more credible \parencite{ref31}, and highly anthropomorphic agents raised the perceived authenticity of corrective health messages \parencite{ref56}. It therefore remains unclear whether a human-like anchor makes an inaccurate claim easier to accept, or whether viewers judge the claim on its accuracy regardless of the anchor.

\subsection{Accuracy, Hedging and Overclaiming in Health Claims}

The present study manipulated the accuracy of a health claim at three levels: low (an overclaimed claim), medium (a hedged claim) and high (an accurate, evidence-based claim). The high-accuracy claim was defensible, because physical activity is associated with a lower risk of depression and reduces symptoms of depression and anxiety \parencite{ref57,ref62}. The low-accuracy claim mirrored the exaggeration that is common in health news and press releases \parencite{ref1,ref64}. The medium-accuracy claim did not misstate the evidence, but it conveyed it with less certainty and less detail, so it was placed between the other two levels. Communicating uncertainty does not necessarily erode trust, and its effects depend on how it is expressed \parencite{ref18,ref28,ref68}. Intellectual humility can even raise trust \parencite{ref41}. Nonetheless, a claim that states the evidence accurately was expected to be trusted and believed more than a hedged or an overclaimed claim.

\subsection{Gaze on Talking Heads and Synthetic Video}

Faces attract most of the gaze when viewers watch people speak, and gaze moves from the eyes to the mouth during speech \parencite{ref9,ref69}. In television news, other screen elements compete with the presenter for attention \parencite{ref30}. Photorealistic avatars were rarely detected as artificial, yet their eye regions attracted more fixations \parencite{ref55}. Gaze also follows the perceived authenticity of AI-generated videos \parencite{ref61}, and eye movements differ between real and fake videos \parencite{ref27}. Attention to the face predicted the evaluation of human, but not virtual, influencers \parencite{ref19}. Webcam eye tracking captures such attentional effects during video viewing, albeit with lower spatial accuracy than laboratory systems \parencite{ref47}. The present study therefore used coarse areas of interest (AOIs), namely the anchor and the newsroom video wall behind the anchor.

\subsection{Contributions}

This study makes three contributions. First, it offers a perceptual test of graded human-likeness in generated news anchors. The three anchors were produced with one generative pipeline and showed the same presenter in the same framing and scene, so the graded account and the uncanny valley could be contrasted. Second, it crosses the anthropomorphism of the anchor with the accuracy of a health claim. The credibility gained through human-likeness can therefore be compared directly with the credibility lost through overclaiming. Third, it applies webcam eye tracking to generated video with AOIs that are identical for all clips. This prevents differences in AOI size between conditions from appearing as differences in attention.

\subsection{The Present Study: Aims, Research Questions and Hypotheses}

Two questions remain open. First, it is unclear whether the human-likeness of an AI news anchor raises trust and credibility in a graded way (i.e., a humanness premium), or whether a near-human anchor is penalised. Second, it is unclear whether a human-like anchor makes an inaccurate health claim more believable, or whether viewers judge the content on its own merits. The present study addressed both questions.

The study had three aims. The first was to test whether the anthropomorphism of the anchor changes trust and credibility. The second was to test whether the accuracy of the information changes trust and credibility. The third was to test whether anthropomorphism and accuracy interact, that is, whether a human-like anchor protects an inaccurate message.

Three hypotheses were tested. Hypothesis 1 (H1) stated that the high-anthropomorphism anchor would elicit higher trust and higher credibility than the low- and the medium-anthropomorphism anchors \parencite{ref3,ref8,ref70}. Hypothesis 2 (H2) stated that the high-accuracy message would elicit higher trust and higher credibility than the low- and the medium-accuracy messages \parencite{ref64,ref68}. Hypothesis 3 (H3) stated that anthropomorphism and accuracy would interact, such that the combination of high anthropomorphism and high accuracy would yield the highest, and the combination of low anthropomorphism and low accuracy the lowest, trust and credibility \parencite{ref10,ref33}.

Three research questions were also examined. Research Question 1 (RQ1) asked whether the effect of the anthropomorphism manipulation is carried by perceived humanness, as measured after each clip \parencite{ref21,ref24}. Research Question 2 (RQ2) asked whether anthropomorphism and accuracy change the share of viewing time spent on the anchor and on the video wall behind the anchor \parencite{ref55,ref61}. Research Question 3 (RQ3) asked whether attention to the anchor predicts trust and credibility within and between participants \parencite{ref19}.

\section{Method}

\subsection{Participants}

Ninety-three adults took part. They were recruited on the campus of The American College of Greece through convenience sampling. Participation was voluntary and unpaid. One participant was excluded because the first eye-tracking calibration failed three times and only six of the nine clips were seen. The analysed sample comprised 92 participants (54 women, 34 men, 2 who preferred not to say, 2 self-described; age \textit{M} = 22.74 years, \textit{SD} = 3.57, range 18–41). All participants rated their English reading, understanding and writing as good to excellent (\textit{M} = 6.24 on a 1–7 scale, \textit{SD} = 0.74). Data were collected between February and July 2026.

An a priori power analysis with the Superpower package in R \parencite{ref43} indicated that 16 participants would give 95\% power to detect a medium main effect of either within-subjects factor (\textit{f} = .25, α = .05, \textit{r} = .50 among the repeated measures) in a 3 × 3 within-subjects design. The analysed sample is more than five times this number.

The study was approved by the Ad hoc Ethics Committee of the Department of Psychology, The American College of Greece. Participants gave written informed consent and were debriefed at the end of the session.

\subsection{Design}

The study used a 3 × 3 fully within-subjects design. Anthropomorphism of the anchor (low, medium, high) was crossed with information accuracy of the spoken health claim (low, medium, high), which gave nine clips. Every participant watched all nine clips in a random order. The dependent variables were trust in the anchor and the perceived credibility of the report, rated after each clip. Perceived anthropomorphism and perceived accuracy served as manipulation checks. The shares of viewing time spent on the anchor and on the video wall were the gaze measures. Presentation position was a covariate.

\subsection{Stimuli}

\subsubsection{The Anchor and the Anthropomorphism Manipulation}

\begin{figure*}[!tp]\centering
\includegraphics[width=\textwidth]{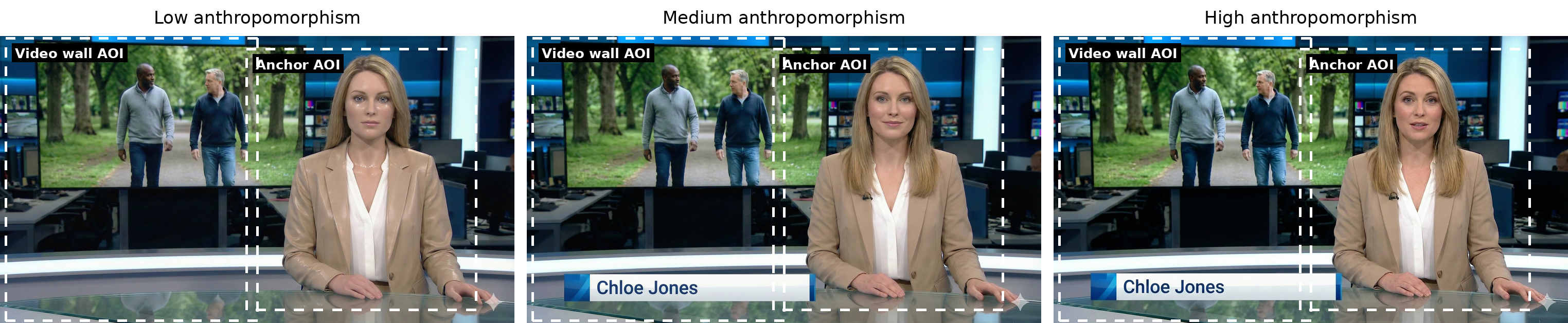}
\caption{\textit{Stills of the Three Anchors and the Harmonised Areas of Interest}. \textit{Note.} Stills of the low-, medium- and high-anthropomorphism versions of the anchor (left to right) with the same desk, framing, lighting and newsroom background. Dashed rectangles are the harmonised areas of interest used in the primary gaze analyses, identical for all nine clips: the anchor (48–92\% of the width of the stage, i.e., the display area of the experiment builder, and 17–83\% of its height) and the video wall (2–50\% and 14–86\%). The low-anthropomorphism version has no name tag. Each still was animated into three 8-s clips, one per information-accuracy level.}\label{fig:1}
\end{figure*}

The stimuli were produced with a two-stage generative pipeline. In the first stage, a fictional news anchor (“Chloe Jones”, a woman of about 35 years) was created in three versions with the Nano Banana Pro image model (Google) (Gemini 3 Pro Image, preview release) in January 2026, from one text prompt per version (verbatim prompts in the Supplementary Methods). The three still images kept the same desk, framing, lighting, wardrobe and newsroom background, which included a large video wall showing two middle-aged men walking in a park (Figure~\ref{fig:1}). Only the rendering of the anchor and the name tag differed between them. The three versions ranged from photorealistic, with natural skin texture (high), to computer-generated, with smoother skin and slightly glassy eyes (medium), and humanoid, with silicone-like skin and glossy clothing (low; full descriptions in the Supplementary Methods). The low version had no name tag, because a name is itself an anthropomorphic cue \parencite{ref70}.

In the second stage, each still was animated into three clips, one per accuracy level, by image-to-video generation with the Veo 3.1 video model through Google Flow in January 2026. Each prompt supplied the still as the reference image, the motion and voice instructions of the level and the claim verbatim, and the model synthesised the speech (verbatim prompts in the Supplementary Methods). Each still and each clip was generated once from its final prompt and was used as generated. Because every clip started from one of the three stills, the camera, framing and setting were identical in all nine clips. The motion and voice instructions differed by level, from expressive and warm (high) to mechanical and monotone (low). Within a level, the three clips were generated from the same still with the same motion and voice instructions and differed in the claim that the anchor spoke. The clips were rendered at 1920 × 1080 pixels and 24 frames per second with stereo sound (AAC, 48 kHz). Each clip lasted 8.0 s and was played with sound through headphones; the clip screen stayed on for about 8.4 s (median; interquartile range 8.2–8.7 s), which included loading.

\subsubsection{The Information-Accuracy Manipulation}

In every clip, the anchor delivered one of three two-sentence claims about physical activity and mental health. The claims were matched in length (21–23 words). The high-accuracy claim was consistent with the evidence from systematic reviews \parencite{ref57,ref62}: “Regular physical activity can reduce anxiety and depression symptoms over time. Even short daily walks can produce measurable mood benefits within weeks.” The medium-accuracy claim was hedged and uncertain: “Exercise may support mood and stress management. Even short walks can help people feel better, but the impact varies across individuals.” The low-accuracy claim was overclaimed and false: “A short daily walk prevents anxiety and depression for most adults. The benefits are the same for everyone, regardless of age or stress.”

\subsection{Measures}

\subsubsection{Trust in the Anchor}

Trust was measured after each clip with the three-item short Trust in Automation Scale (S-TIAS; \cite{ref37,ref51}). The items (“I am confident in …”, “… is reliable”, “I can trust …”) were worded to refer to the anchor and rated from 1 (\textit{not at all}) to 7 (\textit{extremely}). The mean of the three items was the trust score. Internal consistency at the trial level was high (Cronbach’s α = .94).

\subsubsection{Perceived Credibility of the Report}

Credibility was measured with the content-validity subscale of the Information Quality Scale \parencite{ref45}, with “the e-commerce platform” replaced by “the video”. The five items (the information in the video is believable, accurate, reliable; the reputation of the source is adequate; the reputation of the information is adequate) were rated from 1 (\textit{strongly disagree}) to 5 (\textit{strongly agree}). The mean of the first three items was the credibility score (α = .87). The mean of all five items served as a robustness check (α = .90), and the single item “The information in the video is accurate” served as the manipulation check for accuracy.

\subsubsection{Perceived Anthropomorphism}

Perceived anthropomorphism was measured with the anthropomorphism subscale of the Godspeed questionnaire \parencite{ref5}, which is the standard manipulation check in this field \parencite{ref48}. The five semantic-differential items (fake–natural, machinelike–humanlike, unconscious–conscious, artificial–lifelike, moving rigidly–moving elegantly) were rated from 1 to 5. The mean score was used (α = .96).

\subsection{Apparatus and Eye Tracking}

The experiment ran in Gorilla Experiment Builder \parencite{ref2} in the Chrome browser on laboratory computers (Windows 10; 1920 × 1080-pixel displays) with headphones. Participants sat unrestrained in front of the screen. Gaze was recorded with Gorilla’s webcam eye-tracking module, which is based on WebGazer.

Gaze was sampled at the frame rate of the webcam (usable sample: \textit{M} = 44.3 Hz, \textit{SD} = 7.5). The eye tracker was calibrated before the first clip and again after the fifth clip, and each calibration was checked with a 5-point validation. Gorilla accepted a calibration when the validation met the accuracy criterion of its eye-tracking module and allowed up to three attempts; the first calibration succeeded at the first attempt for 82 participants, at the second for 9 and at the third for 1 (second calibration: 85, 6 and 1). The mean validation error across the two calibrations was 116 pixels (\textit{SD} = 43; about 6\% of the display width). No fixation detection was applied. Dwell time in an area of interest (AOI) was computed from the raw gaze samples as the sum of the intervals between consecutive samples inside the AOI, and was divided by the sum of all inter-sample intervals of the trial (i.e., the share of viewing time).

Three AOIs were defined: the anchor, the video wall behind the anchor, and the whole video frame. The AOI rectangles drawn in the experiment builder were not identical across clips; in particular, the anchor rectangle was narrower for the high-anthropomorphism clips. To avoid an artefact, the primary gaze measures used harmonised rectangles, defined before any gaze model was fitted as the union of each AOI’s rectangles over the nine clips and applied to every clip (Figure~\ref{fig:1}). The models on the rectangles as drawn are reported in Supplementary Table S3.

\subsection{Procedure}

Participants were tested individually in a computer laboratory. The consent form described the study as research on interactions with AI avatars and stated that some of the information might be inaccurate; the anthropomorphism and accuracy levels were explained at the debriefing. After giving consent, they put on the headphones and the eye tracker was calibrated. The nine clips were presented in a random order, five before and four after a second calibration. After each clip, participants completed three short questionnaires, each on its own screen: the Godspeed anthropomorphism items, the five Information Quality items and the three trust items. After the last clip, they completed the demographic questions and the seriousness check and were debriefed. A session lasted about 15 min.

\subsection{Data Quality and Exclusions}

The exclusion rules were set before the analyses. For the gaze data, 12 participants whose webcam recorded fewer than 10 samples per second on average were excluded (all at about 2.5 Hz). At the trial level, recordings with a sampling rate below 10 Hz, with fewer than 50\% of samples on screen, or with stalled video playback were excluded. The gaze analyses therefore used 696 of 834 trials from 80 participants (69 participants kept all nine trials; Supplementary Methods).

\subsection{Statistical Analysis}

All analyses were run in R 4.3.3 with lme4 1.1-35.1 \parencite{ref6}, lmerTest 3.1-3, emmeans 1.10.0, effectsize 0.8.6, performance 0.10.8, afex 1.3-1, ordinal 2023.12-4 \parencite{ref14}, psych 2.4.1 and ggplot2 3.4.4. The analysis script, the model outputs and the figure code are shared with the data.

Each rating (perceived anthropomorphism, perceived accuracy, trust, credibility and the five-item robustness score) was analysed with a linear mixed-effects model on the 828 trial-level scores. The fixed part contained anthropomorphism, accuracy, their interaction and the z-scored presentation position. The by-participant random part was the most complex structure of a pre-specified ladder that converged without a singular fit (\cite{ref4}; Supplementary Table S4). Because the design has one clip per cell, the clip and the condition are confounded, so no stimulus random effect could be estimated \parencite{ref38}.

Fixed effects were tested with Type III \textit{F}-tests (Satterthwaite degrees of freedom; sum-to-zero contrasts). Estimated marginal means (EMMs) with 95\% confidence intervals (CIs), pairwise contrasts, polynomial trends and simple effects were obtained with emmeans. The effect size of each fixed term was the semi-partial \textit{R}² (\textit{sr}\textsuperscript{2}), the share of total variance that the term uniquely explains (\cite{ref53}; Supplementary Methods). Continuous predictors were z-scored, and their effects are reported as standardised β. Standardised differences (\textit{d}) were computed as the contrast divided by the total standard deviation of the model. Multiplicity was controlled with the Holm procedure within explicit families (\cite{ref34}; Supplementary Methods). The single-item accuracy check and the trust sum score, which was skewed towards the scale minimum, were also analysed as cumulative-link mixed models (Supplementary Tables S1 and S8). As a further robustness check, 3 × 3 repeated-measures ANOVAs were run on the participants’ cell values (Supplementary Table S2), and only these ANOVAs report partial eta squared (η\textsubscript{p}\textsuperscript{2}).

To test whether the anthropomorphism effects are carried by perceived humanness (RQ1), the trust and credibility models were refitted with each trial’s Godspeed score entered as a within-person-centred term (the trial’s deviation from the participant’s mean) and a between-person term (the participant’s mean). Gaze was analysed with one linear mixed-effects model per AOI on the share of viewing time, with anthropomorphism, accuracy, their interaction, presentation position and calibration error as fixed effects and by-participant random effects. Dwell on the anchor was analysed as the raw share, and dwell on the video wall and on the whole frame as the empirical logit of the share, because their raw-share residuals were skewed and heteroscedastic (raw-share sensitivity models in Supplementary Table S3). Finally, the within- and between-person dwell shares on the anchor and on the video wall (empirical logit for the video wall) were added to the trust and credibility models to test whether attention predicts the ratings (RQ3). All tests were two-sided with α = .05.

\section{Results}

\subsection{Sample Characteristics and Data Quality}

Table~\ref{tab:1} presents the sample. The 12 participants excluded from the gaze analyses did not differ from the 80 participants with usable eye-tracking data in age, gender, English proficiency, the share of gaze samples on screen or calibration error (all \textit{p} ≥ .13). They differed only in the webcam sampling rate (2.6 vs. 44.3 Hz).

\begin{table*}[!tp]
\caption{\textit{Sample characteristics of the analysed sample and of the participants with and without usable eye-tracking data.}}\label{tab:1}
\centering\footnotesize\setlength{\tabcolsep}{4pt}\renewcommand{\arraystretch}{1.18}
\begin{tabular}{L{0.32727\dimexpr\textwidth-48pt\relax}L{0.12727\dimexpr\textwidth-48pt\relax}L{0.20000\dimexpr\textwidth-48pt\relax}L{0.15455\dimexpr\textwidth-48pt\relax}L{0.13636\dimexpr\textwidth-48pt\relax}L{0.05455\dimexpr\textwidth-48pt\relax}}
\toprule
Characteristic & All (\textit{N} = 92) & Usable gaze (\textit{n} = 80) & Excluded from gaze (\textit{n} = 12) & Test & \textit{p} \\
\midrule
Age (years) & 22.74 (3.57) & 22.73 (3.36) & 22.83 (4.93) & t(12.6) = −0.07 & .943 \\
Gender: Female & 54 (58.7\%) & 48 (60.0\%) & 6 (50.0\%) & Fisher's exact & .410 \\
Gender: Male & 34 (37.0\%) & 29 (36.2\%) & 5 (41.7\%) &  &  \\
Gender: Prefer not to say & 2 (2.2\%) & 1 (1.2\%) & 1 (8.3\%) &  &  \\
Gender: Self-described & 2 (2.2\%) & 2 (2.5\%) & 0 (0.0\%) &  &  \\
Self-rated English proficiency (1–7) & 6.24 (0.74) & 6.23 (0.75) & 6.25 (0.71) & t(14.9) = −0.07 & .942 \\
Gaze sampling rate (Hz) & 38.84 (15.78) & 44.29 (7.52) & 2.55 (0.08) & t(79.1) = 49.64 & < .001 \\
Gaze samples on screen (proportion) & 0.93 (0.11) & 0.94 (0.11) & 0.91 (0.15) & t(12.9) = 0.69 & .505 \\
Calibration validation error (px) & 118.73 (44.14) & 115.82 (43.48) & 138.14 (45.49) & t(14.2) = −1.59 & .133 \\
\bottomrule\end{tabular}
\par\vspace{4pt}\begin{minipage}{\textwidth}\footnotesize \textit{Note.} Welch's \textit{t}-test and Fisher's exact test comparing participants with usable eye-tracking (mean webcam sampling rate ≥ 10 Hz) with those excluded from the gaze analyses (all 12 excluded participants were recorded at ≈ 2.5 Hz, i.e., the sampling-rate difference is the exclusion criterion itself). Calibration validation error = mean point-to-point error of the two 5-point calibration checks, in screen pixels (1920 × 1080 display).\end{minipage}
\end{table*}

\subsection{Descriptive Statistics and Reliability}

Table~\ref{tab:2} reports the descriptive statistics of all measures and their internal consistency.

\begin{table*}[!tp]
\caption{\textit{Descriptive statistics of the measures (participant means over the nine videos) and internal consistency.}}\label{tab:2}
\centering\footnotesize\setlength{\tabcolsep}{4pt}\renewcommand{\arraystretch}{1.18}
\begin{tabular}{L{0.67500\dimexpr\textwidth-56pt\relax}L{0.02500\dimexpr\textwidth-56pt\relax}L{0.05000\dimexpr\textwidth-56pt\relax}L{0.05000\dimexpr\textwidth-56pt\relax}L{0.05000\dimexpr\textwidth-56pt\relax}L{0.11250\dimexpr\textwidth-56pt\relax}L{0.03750\dimexpr\textwidth-56pt\relax}}
\toprule
Measure & \textit{n} & \textit{M} & \textit{SD} & \textit{Mdn} & Range & α \\
\midrule
Trust in the anchor (S-TIAS, 1–7) & 92 & 2.92 & 1.14 & 3.02 & 1.00–6.00 & .94 \\
Perceived credibility (IQS items 1–3, 1–5) & 92 & 3.03 & 0.51 & 3.06 & 1.04–4.00 & .87 \\
IQS content validity (5 items, 1–5) & 92 & 2.77 & 0.51 & 2.76 & 1.02–3.89 & .90 \\
Perceived anthropomorphism (Godspeed, 1–5) & 92 & 2.47 & 0.55 & 2.51 & 1.18–3.69 & .96 \\
Perceived accuracy (IQS item 2, 1–5) & 92 & 3.15 & 0.58 & 3.11 & 1.00–4.11 & — \\
Dwell on the anchor (share of trial time) & 80 & 0.59 & 0.17 & 0.60 & 0.08–0.92 & — \\
Dwell on the video wall (share of trial time) & 80 & 0.24 & 0.13 & 0.22 & 0.04–0.61 & — \\
Dwell on the whole video frame (share of trial time) & 80 & 0.87 & 0.13 & 0.91 & 0.33–1.00 & — \\
\bottomrule\end{tabular}
\par\vspace{4pt}\begin{minipage}{\textwidth}\footnotesize \textit{Note.} S-TIAS = short Trust in Automation scale (three items, 1–7); IQS = Information Quality Scale (items 1–3 = believable, accurate, reliable; items 4–5 = source and information reputation; 1–5); Godspeed = anthropomorphism subscale of the Godspeed questionnaire (five semantic-differential items, 1–5). α = Cronbach's alpha at the trial level (828 ratings). Dwell shares use the harmonised areas of interest (identical rectangles for all nine videos) and are computed over usable trials. Cell-level distributions and model-based means are shown in Figures~\ref{fig:2} and~\ref{fig:3} and Supplementary Figure S1.\end{minipage}
\end{table*}

\subsection{Manipulation Checks}

The anthropomorphism manipulation was effective (Table~\ref{tab:3}; Supplementary Figure S1A). Perceived anthropomorphism rose from the low (EMM = 1.29 [1.21, 1.36]) to the medium (2.66 [2.51, 2.82]) to the high level (3.46 [3.27, 3.65]), \textit{F}(2, 90.8) = 258.72, \textit{p} < .001, \textit{sr}\textsuperscript{2} = .524; all three pairwise contrasts were significant (Holm \textit{p} < .001; \textit{d} = 1.05 to 2.89; Supplementary Table S5). However, the accuracy of the message also changed perceived anthropomorphism, \textit{F}(2, 545.9) = 43.28, \textit{p} < .001, \textit{sr}\textsuperscript{2} = .020, and the two factors interacted, \textit{F}(4, 545.4) = 26.65, \textit{p} < .001, \textit{sr}\textsuperscript{2} = .024. The interaction was driven by one clip: the medium-anthropomorphism anchor that delivered the low-accuracy claim was perceived as much less human (2.05 [1.87, 2.23]) than the same anchor with the medium- (3.00) or the high-accuracy claim (2.95; Supplementary Table S6).

\begin{table*}[!tp]
\caption{\textit{Linear mixed models of the manipulation checks, trust and credibility: Type III F-tests.}}\label{tab:3}
\centering\footnotesize\setlength{\tabcolsep}{4pt}\renewcommand{\arraystretch}{1.18}
\begin{tabular}{L{0.40000\dimexpr\textwidth-40pt\relax}L{0.14000\dimexpr\textwidth-40pt\relax}L{0.18000\dimexpr\textwidth-40pt\relax}L{0.14000\dimexpr\textwidth-40pt\relax}L{0.14000\dimexpr\textwidth-40pt\relax}}
\toprule
Effect & \textit{F} & \textit{df} & \textit{p} & \textit{sr}\textsuperscript{2} \\
\midrule
\multicolumn{5}{@{}l}{\textit{Perceived anthropomorphism (Godspeed)}} \\
\hspace*{1em}Anthropomorphism & 258.72 & 2, 90.8 & < .001 & .524 \\
\hspace*{1em}Information accuracy & 43.28 & 2, 545.9 & < .001 & .020 \\
\hspace*{1em}Anthropomorphism × Accuracy & 26.65 & 4, 545.4 & < .001 & .024 \\
\hspace*{1em}Presentation position & 0.65 & 1, 681.1 & .421 & .000 \\
\multicolumn{5}{@{}l}{\textit{Perceived accuracy (IQS item 2)}} \\
\hspace*{1em}Anthropomorphism & 39.46 & 2, 91.1 & < .001 & .108 \\
\hspace*{1em}Information accuracy & 14.71 & 2, 91.4 & < .001 & .050 \\
\hspace*{1em}Anthropomorphism × Accuracy & 1.03 & 4, 364.2 & .391 & .002 \\
\hspace*{1em}Presentation position & 16.44 & 1, 644.6 & < .001 & .009 \\
\multicolumn{5}{@{}l}{\textit{Trust (S-TIAS)}} \\
\hspace*{1em}Anthropomorphism & 42.63 & 2, 166.9 & < .001 & .104 \\
\hspace*{1em}Information accuracy & 18.34 & 2, 636.0 & < .001 & .010 \\
\hspace*{1em}Anthropomorphism × Accuracy & 4.50 & 4, 635.9 & .001 & .005 \\
\hspace*{1em}Presentation position & 15.43 & 1, 667.3 & < .001 & .004 \\
\multicolumn{5}{@{}l}{\textit{Credibility (IQS 1–3)}} \\
\hspace*{1em}Anthropomorphism & 48.82 & 2, 91.0 & < .001 & .168 \\
\hspace*{1em}Information accuracy & 17.91 & 2, 91.5 & < .001 & .051 \\
\hspace*{1em}Anthropomorphism × Accuracy & 2.11 & 4, 363.8 & .079 & .003 \\
\hspace*{1em}Presentation position & 18.28 & 1, 626.2 & < .001 & .008 \\
\multicolumn{5}{@{}l}{\textit{IQS-5 (robustness)}} \\
\hspace*{1em}Anthropomorphism & 53.08 & 2, 90.9 & < .001 & .196 \\
\hspace*{1em}Information accuracy & 18.58 & 2, 91.6 & < .001 & .051 \\
\hspace*{1em}Anthropomorphism × Accuracy & 4.89 & 4, 363.8 & < .001 & .005 \\
\hspace*{1em}Presentation position & 16.30 & 1, 616.3 & < .001 & .005 \\
\bottomrule\end{tabular}
\par\vspace{4pt}\begin{minipage}{\textwidth}\footnotesize \textit{Note.} Trial-level models (828 trials, 92 participants) with by-participant random intercepts and slopes (the first structure of the pre-specified ladder that converged without a singular fit; Table S4); Satterthwaite degrees of freedom; sum-to-zero contrasts; presentation position z-scored. One video per cell: stimulus and condition are confounded, so no stimulus random effect can be estimated. \textit{sr}\textsuperscript{2} = semi-partial \textit{R}² (share of the total variance uniquely explained by the term). Marginal / conditional \textit{R}²: perceived anthropomorphism .55 / .81; perceived accuracy .17 / .64; trust .14 / .76; credibility .23 / .72; IQS-5 .25 / .77. The single-item accuracy check was also analysed as a cumulative-link mixed model (Table S1). Estimated marginal means are shown in Figure~\ref{fig:2} and Supplementary Figure S1.\end{minipage}
\end{table*}

The accuracy manipulation was partly effective (Table~\ref{tab:3}; Supplementary Figure S1B). Perceived accuracy differed by accuracy level, \textit{F}(2, 91.4) = 14.71, \textit{p} < .001, \textit{sr}\textsuperscript{2} = .050. The low-accuracy claim was rated as less accurate (2.84 [2.67, 3.02]) than the medium- (3.40 [3.25, 3.55]) and the high-accuracy claim (3.22 [3.08, 3.35]; both Holm \textit{p} < .001). Contrary to the manipulation, the high-accuracy claim was rated as slightly less accurate than the hedged medium-accuracy claim (difference = 0.18, \textit{t}(91.5) = 2.95, Holm \textit{p} = .004, \textit{d} = 0.22). Perceived accuracy also rose with anthropomorphism, \textit{F}(2, 91.1) = 39.46, \textit{p} < .001, \textit{sr}\textsuperscript{2} = .108, without an interaction, \textit{F}(4, 364.2) = 1.03, \textit{p} = .391. The cumulative-link model of the single item gave the same conclusions (Supplementary Table S1).

\subsection{Trust in the Anchor (H1, H2 and H3)}

Table~\ref{tab:3} reports the \textit{F}-tests and Supplementary Table S10 the contrasts and trends. Anthropomorphism had the largest effect on trust, \textit{F}(2, 166.9) = 42.63, \textit{p} < .001, \textit{sr}\textsuperscript{2} = .104. Trust rose from the low (2.28 [2.02, 2.53]) to the medium (3.02 [2.78, 3.27]) to the high level (3.45 [3.16, 3.74]); all three contrasts were significant (all Holm \textit{p} < .001). The linear trend was large (estimate = 1.17, \textit{p} < .001) and the quadratic trend negative (estimate = −0.33, \textit{t}(635.9) = −3.15, \textit{p} = .002), that is, the gain from medium to high anthropomorphism was smaller than the gain from low to medium. H1 was supported.

Accuracy had a smaller effect on trust, \textit{F}(2, 636.0) = 18.34, \textit{p} < .001, \textit{sr}\textsuperscript{2} = .010. Trust was lowest for the low-accuracy claim (2.72 [2.47, 2.96]) and higher for the medium- (3.07 [2.83, 3.32]; \textit{d} = 0.27, Holm \textit{p} < .001) and the high-accuracy claim (2.96 [2.71, 3.20]; \textit{d} = 0.18, Holm \textit{p} < .001); the medium and high levels did not differ (difference = 0.12, Holm \textit{p} = .054, \textit{d} = 0.09). The quadratic trend was significant (estimate = −0.47, \textit{p} < .001). H2 was supported for the comparison with the overclaimed claim but not for the comparison between the accurate and the hedged claim.

\begin{figure}[!tp]\centering
\includegraphics[width=\columnwidth]{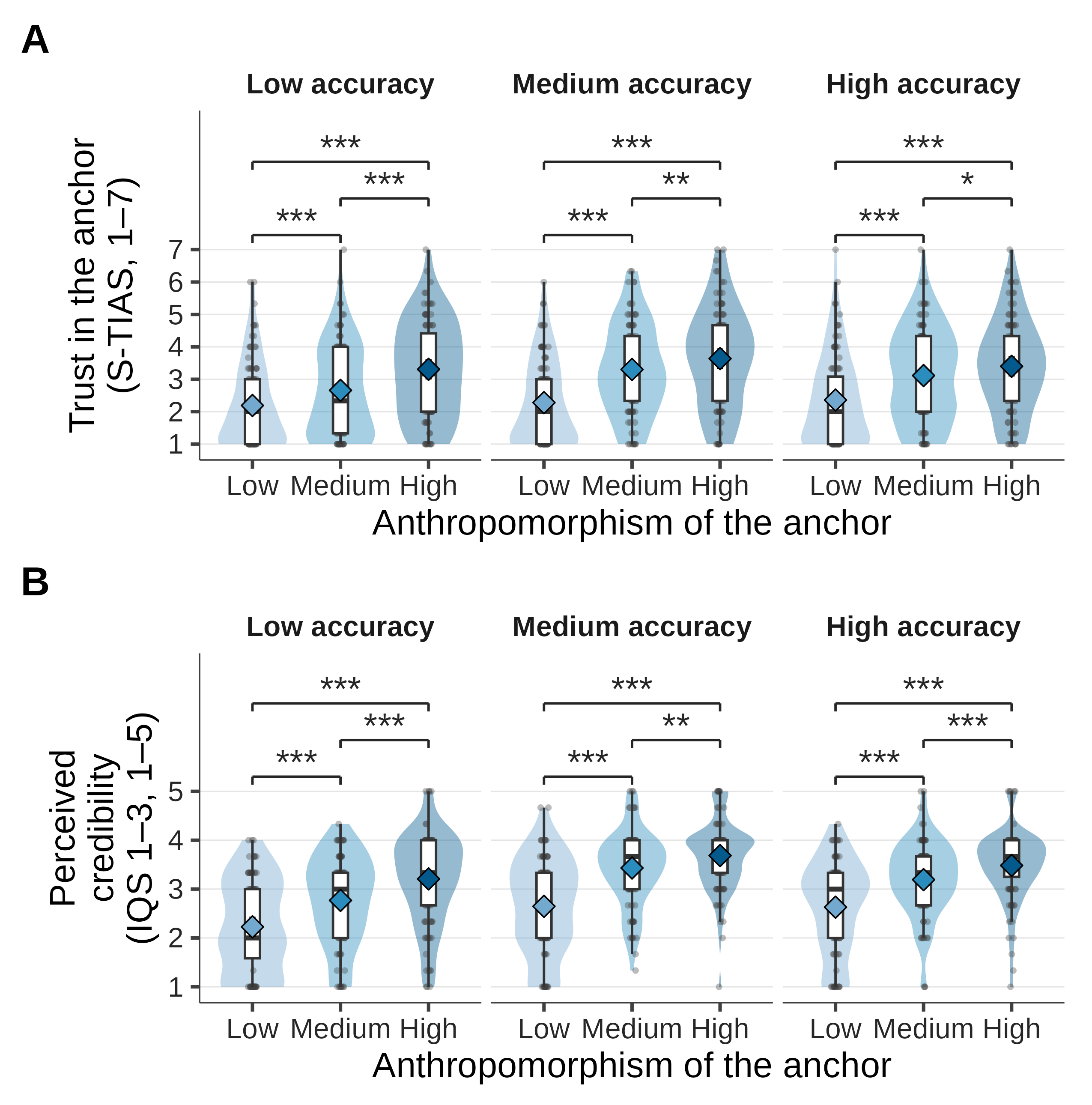}
\caption{\textit{Trust in the Anchor and Perceived Credibility of the Report by Anthropomorphism Within Each Level of Information Accuracy}. \textit{Note.} \textit{N} = 92. (A) Trust (S-TIAS, 1–7). (B) Perceived credibility (IQS items 1–3, 1–5). Violins show the distribution of participants’ ratings of the clip in each cell, dots are individual participants, boxes mark the median and interquartile range (whiskers: 1.5 × IQR), and diamonds with vertical bars are the estimated marginal means and 95\% CIs from the linear mixed models (by-participant random effects; presentation position as covariate). Brackets show the Holm-corrected pairwise contrasts within each panel; * \textit{p} < .05, ** \textit{p} < .01, *** \textit{p} < .001, n.s. = not significant. Trust: anthropomorphism \textit{F}(2, 166.9) = 42.63, \textit{p} < .001; accuracy \textit{F}(2, 636.0) = 18.34, \textit{p} < .001; interaction \textit{F}(4, 635.9) = 4.50, \textit{p} = .001. Credibility: anthropomorphism \textit{F}(2, 91.0) = 48.82, \textit{p} < .001; accuracy \textit{F}(2, 91.5) = 17.91, \textit{p} < .001; interaction \textit{F}(4, 363.8) = 2.11, \textit{p} = .079.}\label{fig:2}
\end{figure}

Anthropomorphism and accuracy interacted, \textit{F}(4, 635.9) = 4.50, \textit{p} = .001, \textit{sr}\textsuperscript{2} = .005 (Figure~\ref{fig:2}A; Supplementary Table S7). With the low-anthropomorphism anchor, accuracy made no difference to trust (all Holm \textit{p} ≥ .313). With the medium-anthropomorphism anchor, the low-accuracy claim was trusted less than the medium- and the high-accuracy claim (both Holm \textit{p} < .001). With the high-anthropomorphism anchor, the low-accuracy claim was trusted less than the medium-accuracy claim (Holm \textit{p} = .004), and the medium-accuracy claim slightly more than the high-accuracy claim (Holm \textit{p} = .042). Conversely, anthropomorphism raised trust within every accuracy level (all Holm \textit{p} ≤ .018). The highest cell was the high-anthropomorphism anchor with the medium-accuracy claim (3.64) and the lowest the low-anthropomorphism anchor with the low-accuracy claim (2.19). H3 was therefore supported only in part: the lowest cell was the predicted one, but accuracy did not add to trust when the anchor was clearly artificial, and the highest cell did not involve the high-accuracy claim.

\subsection{Perceived Credibility of the Report (H1, H2 and H3)}

Credibility showed the same main effects (Table~\ref{tab:3}; Figure~\ref{fig:2}B). Anthropomorphism had the largest effect, \textit{F}(2, 91.0) = 48.82, \textit{p} < .001, \textit{sr}\textsuperscript{2} = .168: credibility rose from 2.50 [2.34, 2.66] to 3.13 [3.01, 3.25] to 3.46 [3.33, 3.59] (all Holm \textit{p} < .001), again with a negative quadratic trend (estimate = −0.30, \textit{p} < .001). Accuracy had a smaller effect, \textit{F}(2, 91.5) = 17.91, \textit{p} < .001, \textit{sr}\textsuperscript{2} = .051: the low-accuracy claim was rated least credible (2.73 [2.58, 2.89]) compared with the medium- (3.25 [3.13, 3.38]; \textit{d} = 0.74) and the high-accuracy claim (3.10 [2.98, 3.22]; \textit{d} = 0.52; both Holm \textit{p} < .001). The hedged claim was rated slightly more credible than the accurate claim (difference = 0.15, \textit{t}(91.4) = 2.93, Holm \textit{p} = .004, \textit{d} = 0.22). The interaction did not reach significance, \textit{F}(4, 363.8) = 2.11, \textit{p} = .079, \textit{sr}\textsuperscript{2} = .003; the low-accuracy claim was rated less credible than the other two claims at every anthropomorphism level (all Holm \textit{p} ≤ .007; Supplementary Table S7). The five-item robustness score reproduced these effects (anthropomorphism \textit{sr}\textsuperscript{2} = .196; accuracy \textit{sr}\textsuperscript{2} = .051), with a significant interaction, \textit{F}(4, 363.8) = 4.89, \textit{p} < .001, \textit{sr}\textsuperscript{2} = .005 (Supplementary Table S5).

The cell means show the practical consequence of the humanness premium (Figure~\ref{fig:2}B). The overclaimed claim delivered by the high-anthropomorphism anchor (3.21 [3.02, 3.39]) was rated above the accurate claim delivered by the low-anthropomorphism anchor (2.63 [2.44, 2.82]), by 0.58 scale points, about one standard deviation of the participant means.

\subsection{Robustness Checks}

The 3 × 3 repeated-measures ANOVAs on the cell values (Greenhouse–Geisser corrected; Supplementary Table S2) gave the same conclusions. The anthropomorphism × accuracy interaction was again significant for trust, \textit{F}(3.38, 307.3) = 4.67, \textit{p} = .002, η\textsubscript{p}\textsuperscript{2} = .05, but not for credibility, \textit{F}(3.63, 330.2) = 2.10, \textit{p} = .088, η\textsubscript{p}\textsuperscript{2} = .02. In a cumulative-link mixed model of the trust sum score (Supplementary Table S8), the effects of anthropomorphism, χ²(2) = 215.38, \textit{p} < .001, and accuracy, χ²(2) = 22.71, \textit{p} < .001, were confirmed. The interaction was not, χ²(4) = 6.31, \textit{p} = .177, so the trust interaction is sensitive to the floor effect.

\subsection{Does Perceived Humanness Carry the Anthropomorphism Effect? (RQ1)}

Because perceived anthropomorphism differed between clips of the same anthropomorphism level, the trust and credibility models were refitted with the Godspeed covariates (Table~\ref{tab:4}). Perceived anthropomorphism was strongly related to both outcomes within participants (trust: β = .333 [.271, .396]; credibility: β = .392 [.316, .467]; both \textit{p} < .001) and, for credibility, also between participants (β = .245 [.155, .335], \textit{p} < .001; trust: β = .149, \textit{p} = .060). With perceived anthropomorphism controlled, the effect of the anthropomorphism manipulation disappeared for trust, \textit{F}(2, 325.4) = 1.19, \textit{p} = .305, and for credibility, \textit{F}(2, 124.7) = 2.46, \textit{p} = .089. The accuracy effect survived in both models (trust: \textit{F}(2, 640.6) = 4.52, \textit{p} = .011; credibility: \textit{F}(2, 94.0) = 9.70, \textit{p} < .001).

\begin{table*}[!tp]
\caption{\textit{Control analysis for manipulation leakage: trust and credibility models with trial-level perceived anthropomorphism (Godspeed) as a covariate.}}\label{tab:4}
\centering\footnotesize\setlength{\tabcolsep}{4pt}\renewcommand{\arraystretch}{1.18}
\begin{tabular}{L{0.53846\dimexpr\textwidth-48pt\relax}L{0.06593\dimexpr\textwidth-48pt\relax}L{0.08791\dimexpr\textwidth-48pt\relax}L{0.06593\dimexpr\textwidth-48pt\relax}L{0.04396\dimexpr\textwidth-48pt\relax}L{0.19780\dimexpr\textwidth-48pt\relax}}
\toprule
Effect & \textit{F} & \textit{df} & \textit{p} & \textit{sr}\textsuperscript{2} & β [95\% CI] \\
\midrule
\multicolumn{6}{@{}l}{\textit{Trust (S-TIAS)}} \\
Anthropomorphism & 1.19 & 2, 325.4 & .305 & .013 & — \\
Information accuracy & 4.52 & 2, 640.6 & .011 & .000 & — \\
Presentation position & 22.70 & 1, 668.2 & < .001 & .005 & — \\
Perceived anthropomorphism (within-person) & 109.20 & 1, 723.1 & < .001 & .040 & .333 [.271, .396] \\
Perceived anthropomorphism (between-person) & 3.62 & 1, 90.1 & .060 & .022 & .149 [−.004, .302] \\
Anthropomorphism × Accuracy & 0.85 & 4, 638.1 & .495 & .000 & — \\
\multicolumn{6}{@{}l}{\textit{Credibility (IQS 1–3)}} \\
Anthropomorphism & 2.46 & 2, 124.7 & .089 & .025 & — \\
Information accuracy & 9.70 & 2, 94.0 & < .001 & .031 & — \\
Presentation position & 27.92 & 1, 630.3 & < .001 & .011 & — \\
Perceived anthropomorphism (within-person) & 103.69 & 1, 603.3 & < .001 & .036 & .392 [.316, .467] \\
Perceived anthropomorphism (between-person) & 28.49 & 1, 91.9 & < .001 & .056 & .245 [.155, .335] \\
Anthropomorphism × Accuracy & 1.93 & 4, 373.6 & .105 & .003 & — \\
\bottomrule\end{tabular}
\par\vspace{4pt}\begin{minipage}{\textwidth}\footnotesize \textit{Note.} Perceived anthropomorphism differed between the videos of the same anthropomorphism level (e.g., the Medium-anthropomorphism / Low-accuracy video was rated \textit{M} = 2.05 vs ≈ 3.0 for the other two Medium videos; Table S6), so each trial's Godspeed rating was entered as a within-person-centred term (trial deviation from the participant's mean) and a between-person term (participant mean), both z-scored. \textit{sr}\textsuperscript{2} = semi-partial \textit{R}²; β = standardised coefficient (outcome standard deviations per standard deviation of the predictor). Unstandardised within-person slopes: trust \textit{b} = 0.44, credibility \textit{b} = 0.33 scale points per Godspeed point (both \textit{p} < .001).\end{minipage}
\end{table*}

\subsection{Visual Attention (RQ2)}

\begin{figure}[!tp]\centering
\includegraphics[width=\columnwidth]{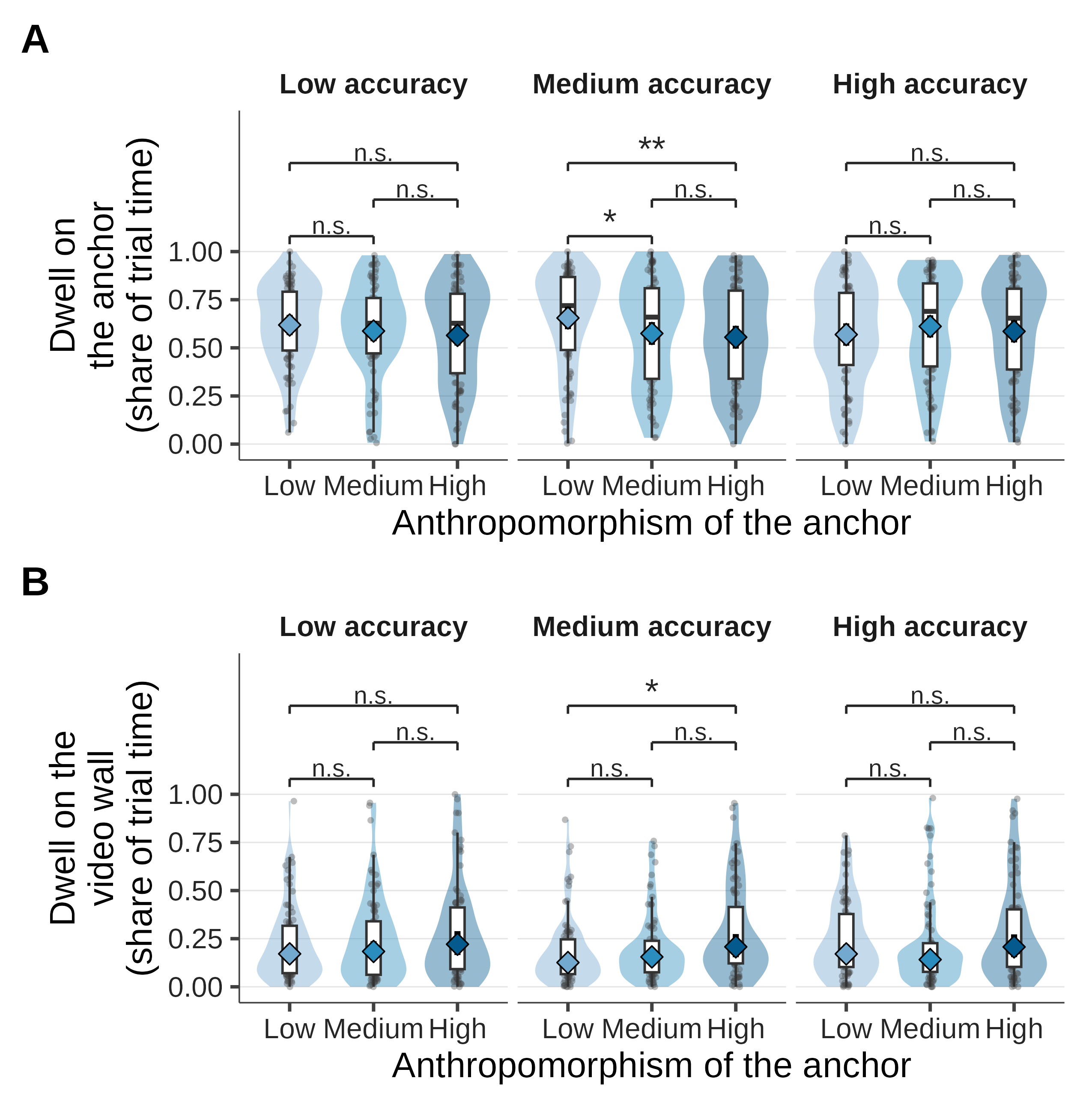}
\caption{\textit{Share of Trial Time Spent on the Anchor and on the Video Wall Behind the Anchor by Anthropomorphism Within Each Level of Information Accuracy}. \textit{Note.} Gaze subsample (\textit{n} = 80; usable trials only). (A) Share of trial time on the anchor. (B) Share of trial time on the video wall behind the anchor. Areas of interest are the harmonised rectangles of Figure~\ref{fig:1} (identical for all nine clips). Violins, dots and boxes show the trial-level shares; diamonds and bars are estimated marginal means and 95\% CIs from linear mixed models with presentation position and calibration error as covariates (box and whisker definitions as in Figure~\ref{fig:2}). The video-wall model was fitted on the empirical logit of the share, and its estimates are back-transformed. Brackets show the Holm-corrected pairwise contrasts within each panel (Table S9); * \textit{p} < .05, ** \textit{p} < .01, *** \textit{p} < .001, n.s. = not significant. Anchor: anthropomorphism \textit{F}(2, 457.2) = 2.97, \textit{p} = .052 (Holm across AOIs \textit{p} = .105); accuracy \textit{F}(2, 77.3) = 0.05, \textit{p} = .949; interaction \textit{F}(4, 457.2) = 2.28, \textit{p} = .060. Video wall (empirical logit): anthropomorphism \textit{F}(2, 164.7) = 4.46, \textit{p} = .013 (Holm \textit{p} = .039); accuracy \textit{F}(2, 529.9) = 1.87, \textit{p} = .155; interaction \textit{F}(4, 529.9) = 0.93, \textit{p} = .445.}\label{fig:3}
\end{figure}

Figure~\ref{fig:3} shows the share of viewing time on the anchor and on the video wall, and Table~\ref{tab:5} reports the gaze models (harmonised AOIs; 696 trials, 80 participants). Dwell on the anchor did not differ significantly by anthropomorphism after correction across AOIs, \textit{F}(2, 457.2) = 2.97, \textit{p} = .052, Holm \textit{p} = .105, \textit{sr}\textsuperscript{2} = .005. Dwell on the video wall did differ (empirical logit), \textit{F}(2, 164.7) = 4.46, \textit{p} = .013, Holm \textit{p} = .039, \textit{sr}\textsuperscript{2} = .012. Viewers spent more time on the video wall when the anchor was highly human-like (back-transformed share = .212 [.167, .264]) than when it was of medium (.159 [.130, .194]; \textit{d} = 0.24, Holm \textit{p} = .015) or low anthropomorphism (.155 [.127, .187]; \textit{d} = 0.26, Holm \textit{p} = .029). Accuracy and the interactions had no significant effect on either AOI (all Holm \textit{p} ≥ .131). Dwell on the whole frame (about 87\%) showed no design effect after correction (interaction \textit{p} = .044, Holm \textit{p} = .131; other \textit{p} ≥ .505). The raw-share models of the video wall and the whole frame led to the same conclusions (Supplementary Table S3).

\begin{table*}[!tp]
\caption{\textit{Mixed models of gaze behaviour: Type III F-tests on the share of trial time spent in each area of interest (raw share or its empirical logit).}}\label{tab:5}
\centering\footnotesize\setlength{\tabcolsep}{4pt}\renewcommand{\arraystretch}{1.18}
\begin{tabular}{L{0.43421\dimexpr\textwidth-48pt\relax}L{0.06579\dimexpr\textwidth-48pt\relax}L{0.10526\dimexpr\textwidth-48pt\relax}L{0.07895\dimexpr\textwidth-48pt\relax}L{0.05263\dimexpr\textwidth-48pt\relax}L{0.26316\dimexpr\textwidth-48pt\relax}}
\toprule
Effect & \textit{F} & \textit{df} & \textit{p} & \textit{sr}\textsuperscript{2} & Holm \textit{p} (across AOIs) \\
\midrule
\multicolumn{6}{@{}l}{\textit{Anchor (harmonised AOI) — raw share}} \\
Anthropomorphism & 2.97 & 2, 457.2 & .052 & .005 & .105 \\
Information accuracy & 0.05 & 2, 77.3 & .949 & .000 & 1.000 \\
Presentation position & 18.98 & 1, 611.4 & < .001 & .012 & — \\
Calibration error & 14.37 & 1, 514.6 & < .001 & .027 & — \\
Anthropomorphism × Accuracy & 2.28 & 4, 457.2 & .060 & .008 & .131 \\
\multicolumn{6}{@{}l}{\textit{Video wall (harmonised AOI) — empirical logit}} \\
Anthropomorphism & 4.46 & 2, 164.7 & .013 & .012 & .039 \\
Information accuracy & 1.87 & 2, 529.9 & .155 & .003 & .465 \\
Presentation position & 54.20 & 1, 602.6 & < .001 & .049 & — \\
Calibration error & 0.28 & 1, 505.8 & .599 & .000 & — \\
Anthropomorphism × Accuracy & 0.93 & 4, 529.9 & .445 & .003 & .445 \\
\multicolumn{6}{@{}l}{\textit{Whole video frame (harmonised AOI) — empirical logit}} \\
Anthropomorphism & 0.18 & 2, 457.0 & .833 & .000 & .833 \\
Information accuracy & 0.69 & 2, 77.5 & .505 & .001 & 1.000 \\
Presentation position & 0.02 & 1, 610.9 & .895 & .000 & — \\
Calibration error & 19.28 & 1, 572.6 & < .001 & .036 & — \\
Anthropomorphism × Accuracy & 2.47 & 4, 457.1 & .044 & .008 & .131 \\
\bottomrule\end{tabular}
\par\vspace{4pt}\begin{minipage}{\textwidth}\footnotesize \textit{Note.} 696 usable trials, 80 participants; by-participant random effects; presentation position and calibration error z-scored. Primary AOIs are harmonised rectangles identical for all nine videos (anchor: x 0.48–0.92, y 0.17–0.83 of the stage; video wall: x 0.02–0.50, y 0.14–0.86); Holm correction across the three primary AOIs for each design effect. Empirical logit = ln[(share + .005) / (1 − share + .005)]. \textit{sr}\textsuperscript{2} = semi-partial \textit{R}². The raw-share models of the video wall and the whole frame and the models on the AOIs as drawn in the experiment builder (narrower for the high-anthropomorphism videos) are given in Table S3. Estimated marginal means are shown in Figure~\ref{fig:3}.\end{minipage}
\end{table*}

With the AOI rectangles as drawn in the experiment builder, the anchor model showed an anthropomorphism effect, \textit{F}(2, 206.9) = 16.62, \textit{p} < .001 (Supplementary Table S3), an artefact of the narrower rectangle drawn for the high-anthropomorphism clips.

\subsection{Does Attention Predict Trust and Credibility? (RQ3)}

Table~\ref{tab:6} reports the dwell coefficients. Attention did not predict trust: neither the within-person nor the between-person share of time on the anchor or on the video wall was related to trust (all \textit{p} ≥ .448). For credibility, trials on which a participant looked at the anchor more than usual received higher credibility ratings (within-person β = .087 [.029, .144], \textit{t}(545.2) = 2.95, \textit{p} = .003, Holm \textit{p} = .013). This corresponds to about 0.08 scale points per standard deviation of within-person dwell. The between-person term for the anchor (β = .051, \textit{p} = .432) and both video-wall terms (\textit{p} ≥ .240) were not significant.

\begin{table*}[!tp]
\caption{\textit{Does attention to the anchor or the video wall predict trust and credibility? Standardised dwell coefficients from the trial-level mixed models.}}\label{tab:6}
\centering\footnotesize\setlength{\tabcolsep}{4pt}\renewcommand{\arraystretch}{1.18}
\begin{tabular}{L{0.46154\dimexpr\textwidth-40pt\relax}L{0.24359\dimexpr\textwidth-40pt\relax}L{0.16667\dimexpr\textwidth-40pt\relax}L{0.05128\dimexpr\textwidth-40pt\relax}L{0.07692\dimexpr\textwidth-40pt\relax}}
\toprule
Predictor & β [95\% CI] & \textit{t} (\textit{df}) & \textit{p} & Holm \textit{p} \\
\midrule
\multicolumn{5}{@{}l}{\textit{Trust (S-TIAS)}} \\
Anchor dwell, within-person & −.001 [−.044, .042] & −0.05 (553.1) & .958 & 1.000 \\
Anchor dwell, between-person & −.064 [−.237, .109] & −0.73 (79.7) & .469 & 1.000 \\
Video-wall dwell, within-person & −.008 [−.053, .038] & −0.33 (577.0) & .741 & 1.000 \\
Video-wall dwell, between-person & −.069 [−.245, .108] & −0.76 (78.9) & .448 & 1.000 \\
\multicolumn{5}{@{}l}{\textit{Credibility (IQS 1–3)}} \\
Anchor dwell, within-person & .087 [.029, .144] & 2.95 (545.2) & .003 & .013 \\
Anchor dwell, between-person & .051 [−.075, .177] & 0.79 (85.1) & .432 & .834 \\
Video-wall dwell, within-person & .037 [−.024, .098] & 1.18 (568.5) & .240 & .720 \\
Video-wall dwell, between-person & −.053 [−.182, .075] & −0.82 (83.3) & .417 & .834 \\
\bottomrule\end{tabular}
\par\vspace{4pt}\begin{minipage}{\textwidth}\footnotesize \textit{Note.} Primary trust and credibility models (Table~\ref{tab:3}) augmented with z-scored within-person-centred and between-person dwell terms (harmonised AOIs; anchor = raw share, video wall = empirical logit); 696 trials, 80 participants. β = standardised coefficient (outcome standard deviations per standard deviation of the dwell term); Holm correction within each outcome's family of four coefficients.\end{minipage}
\end{table*}

\section{Discussion}

This study tested how the anthropomorphism of an AI news anchor and the accuracy of its health claim affect trust and credibility. Trust and credibility rose from the low to the medium to the high anthropomorphism level, with a smaller gain at the top, so H1 was supported. Accuracy had smaller effects. The overclaimed claim was rated lowest, whereas the hedged claim did not differ from the accurate claim in trust and was rated as more credible. H2 was therefore supported only for the comparison with the overclaimed claim. The least trusted clip combined the low-anthropomorphism anchor with the overclaimed claim, as predicted. However, accuracy mattered only once the anchor looked at least moderately human, and the most trusted clip paired the high-anthropomorphism anchor with the hedged claim, so H3 was supported only in part. This trust interaction did not hold in an ordinal model. Turning to the research questions, the anthropomorphism effects were accounted for by perceived anthropomorphism (RQ1). Dwell on the video wall rose with the high-anthropomorphism anchor, whereas the lower dwell on the anchor was not statistically significant after correction (RQ2). Within participants, more attention to the anchor was associated with higher credibility (RQ3).

\subsection{A Humanness Premium Without an Uncanny Dip}

Anthropomorphism had the strongest effects on trust and credibility. These findings align with meta-analyses showing that anthropomorphism increases trust in robots, chatbots and other AI \parencite{ref8,ref59} and with studies of realistic agents and AI news presenters \parencite{ref3,ref11,ref13,ref70}. Notably, the computer-generated medium-anthropomorphism anchor was not penalised, so trust and credibility showed no uncanny dip. Two qualifications apply. Eeriness was not measured, and trust is a weaker index of the uncanny valley than affective ratings \parencite{ref16,ref49}. The photorealistic anchor was also rated well short of fully human, so the stimuli may not have reached the near-human region in which the valley is predicted \parencite{ref52}. Within the range tested, the result agrees with meta-analyses showing that uncanny responses depend on the stimuli and on how they are evaluated \parencite{ref16,ref48}. One perceptual reason may be that each anchor was internally consistent. In still computer-generated faces, eeriness was greatest when the eyes and the skin differed in realism \parencite{ref46}, whereas the appearance, motion and voice of each anchor here were specified at one level of realism. However, the gain from medium to high anthropomorphism was smaller than the gain from low to medium, which indicates diminishing returns, in line with the flattening of likeability at higher levels of human-likeness in robots \parencite{ref48}.

In the control analysis, the effects of the anthropomorphism manipulation were accounted for by perceived anthropomorphism, whereas the accuracy effects remained. This fits accounts in which human-like cues lead people to attribute a mind to non-human agents \parencite{ref21,ref24}, and the MAIN model, in which interface cues shape credibility judgements \parencite{ref66}. This was a covariate control rather than a causal mediation test, and all ratings were collected after each clip, so shared rating processes may contribute. Nonetheless, the results suggest that the premium follows how human the anchor appears to viewers.

\subsection{Accuracy, Overclaiming and Hedging}

The accuracy manipulation was only partly effective. Viewers rated the overclaimed claim as the least accurate, but they rated the hedged claim as slightly more accurate than the evidence-based claim, and trust and credibility followed a similar pattern. The penalty for the overclaimed claim is of practical importance, because exaggeration is common in health news and press releases \parencite{ref1,ref64}. The favourable rating of the hedged claim is in line with evidence that communicating uncertainty does not necessarily erode trust \parencite{ref18,ref28,ref68} and that intellectual humility can increase it \parencite{ref41}. One possible explanation is the wording of the accurate claim. Its promise of “measurable mood benefits within weeks” may have sounded too definite, whereas the hedged claim acknowledged that “the impact varies across individuals”. In addition, each accuracy level had a single script, so the accuracy effects cannot be separated from the specific wording. A study that varies the wording within each accuracy level would test both explanations. Nonetheless, viewers clearly discounted the claim that overstated the evidence.

\subsection{Does a Human-Like Anchor Protect Misinformation?}

The answer to this question is two-sided. On the one hand, viewers rated the overclaimed claim as less credible than the other two claims at every anthropomorphism level, so the human-like anchor did not mask the error. This speaks against simple overtrust \parencite{ref33} and in favour of content-based evaluation \parencite{ref10}. On the other hand, the premium was additive. The overclaimed claim from the high-anthropomorphism anchor (3.21) was rated above the accurate claim from the low-anthropomorphism anchor (2.63) in credibility, by about one standard deviation of the participant means. A human-like anchor thus added credibility that the content did not warrant, although every participant had been told that the anchors were AI avatars. This bears on trust calibration, that is, whether trust in an automated system matches its actual reliability \parencite{ref32,ref44}, and supports concerns about anthropomorphic AI design \parencite{ref58}. Because people detect synthetic presenters and deepfakes poorly \parencite{ref17,ref25,ref55} and video can make information seem more credible \parencite{ref26,ref65}, a realistic AI anchor may combine the advantage of video with a humanness premium.

\subsection{Where Viewers Looked}

The reliable gaze effect concerned the video wall, which viewers looked at longer when the anchor was highly human-like, whereas the lower dwell on the anchor did not survive correction. We postulate that a human-like anchor needed less inspection, so attention moved to the rest of the scene. Synthetic faces draw slightly more fixations to the eye region than real faces \parencite{ref55}, and virtual influencers’ faces drew more fixation time than human faces \parencite{ref19}. In deepfake videos, gaze concentrates on the manipulated face, whereas in real videos it spreads across the scene \parencite{ref27}. Degraded facial animation also lowers the perceived human-likeness of a talking head and changes where viewers look on its face \parencite{ref9}. On this account, the computer-generated and humanoid anchors held attention because their faces and motion departed visibly from human appearance. The photorealistic anchor, in contrast, released attention to the video wall, which competes with the presenter in television news \parencite{ref30}. Dwell on the whole frame did not change, so attention was redistributed within the screen rather than withdrawn from it. The anchor AOI was too coarse to show where on the face viewers looked, so this account is one possible explanation. Separate AOIs for the eyes and the mouth would test it.

Within participants, clips on which a viewer looked at the anchor more than usual were rated as more credible, but not as more trustworthy. This small association agrees with the link between attention to faces and the evaluation of human influencers \parencite{ref19}. Its direction is open: viewers may have looked longer because the claim seemed credible, or found the claim more credible because they looked longer. These results rest on the harmonised rectangles, because the rectangles as drawn would have exaggerated the anthropomorphism effect on the anchor. The risk of such an artefact applies to any eye-tracking study that compares generated versions of a scene. When AOIs are drawn separately for each generated clip, their size can differ between conditions, and a dwell share then changes with the area of the rectangle as well as with attention. Harmonised rectangles are coarser, but they hold the AOI constant across conditions, so that only gaze can vary.

\subsection{Practical Implications}

For designers of generative presenter systems, the central result is that anthropomorphism raised trust and credibility at every level of accuracy, including the overclaimed claim. Surface features of an interface can raise trust without any link to the capabilities of the system, so the design goal is appropriate rather than greater trust \parencite{ref44}. A pipeline that renders more realistic presenters should therefore verify the claims its presenters voice before a clip is rendered. Disclosure is a second safeguard, but labels have had mixed effects \parencite{ref58}, and disclosing an AI anchor lowered the credibility of both the anchor and its news \parencite{ref35}. The wording and the placement of disclosure therefore need to be tested together with realism. Finally, communication quality can matter more than appearance \parencite{ref10,ref15}. Because the hedged claim was not penalised here, calibrated language may offer a route to credibility that does not depend on realism.

The same two safeguards apply to broadcasters who adopt realistic AI anchors. For educators, the favourable rating of the hedged claim suggests that media literacy interventions should teach the difference between responsible scientific caution and vague uncertainty.

\subsection{Limitations and Future Directions}

The study has several strengths: a fully crossed within-subjects design, a manipulation check for each factor, trial-level mixed-effects models, a leakage control and gaze data. Its limitations point to six directions for future research. First, each cell of the design had one clip, so clip and condition were confounded and the inferences are conditional on the nine clips \parencite{ref38}. Future studies should use several anchors that vary in gender, age and ethnicity, and several scripts, and should model the stimuli as a random factor. Second, one medium-anthropomorphism clip was perceived as less human than the other two clips of its level, and the design cannot separate the effect of its claim from that of its rendering. Future studies should pretest every generated clip for perceived anthropomorphism and perceived accuracy, and should vary the motion and the voice of the anchor separately. Third, each clip lasted about 8 s and covered a single health topic, so longer reports on several topics, including political news, are needed.

Fourth, trust and credibility were self-reported, so behavioural measures of reliance, sharing and recall should be added \parencite{ref7}. Fifth, the sample consisted of young students, who may be more familiar with AI than older viewers \parencite{ref35}, so older and less AI-experienced viewers should be tested. Sixth, webcam eye tracking has lower spatial accuracy than laboratory systems. The mean validation error was about 116 pixels, and 12 participants were excluded from the gaze analyses because their webcams recorded at about 2.5 Hz. Future studies should use laboratory eye trackers and define identical AOIs for all clips before data collection.

\subsection{Conclusion}

Anthropomorphic AI news anchors are trusted more and their reports are perceived as more credible, in line with how human the anchor appears and without an uncanny dip in either rating. Viewers still discount an overclaimed health claim, but the overclaimed claim from the human-like anchor is rated above the accurate claim from the machine-like anchor. Advances in the realism of AI presenters therefore need equally strong safeguards for the accuracy of the information they broadcast. Future research should replicate these findings by using different anchors and claims, while adding behavioural measures of reliance on information delivered by AI agents.

\section*{Ethics Approval and Consent}
The study was approved by the Ad hoc Ethics Committee of the Department of Psychology, The American College of Greece (approval of 6 February 2026). Participants gave written informed consent and were debriefed at the end of the session.

\section*{Data Availability}
The data, analysis code (R and Python), the nine videos and all materials are openly available on the Open Science Framework at \url{https://doi.org/10.17605/OSF.IO/ZUSXJ}.

\section*{Conflicts of Interest}
We have no conflicts of interest to disclose.

\section*{Funding}
This research received no external funding.

\section*{Author Contributions (CRediT)}
Conceptualization, A.S. and P.K.; methodology, A.S. and P.K.; software, P.K.; validation, A.S., E.K. and P.K.; formal analysis, P.K.; investigation, A.S., K.M. and P.K.; resources, E.K. and P.K.; data curation, A.S., K.M. and P.K.; writing—original draft preparation, A.S., K.M. and P.K.; writing—review and editing, A.S., K.M., E.K. and P.K.; visualization, P.K.; supervision, P.K.; project administration, E.K. and P.K.; funding acquisition, P.K. All authors have read and agreed to the published version of the manuscript.

\section*{Acknowledgments}
We thank the students of The American College of Greece who took part.

During the preparation of this work the authors used Anthropic Claude (Claude app; September–December 2026) to assist with organising the literature, coding of the analysis scripts, language refinement, and manuscript editing. The authors reviewed, verified, and edited all outputs and take full responsibility for the content of this work. Generative AI tools are not authors and received no CRediT roles.

\section*{Author identifiers}
ORCID iDs: A.S., \url{https://orcid.org/0009-0001-1661-4002}; K.M., \url{https://orcid.org/0009-0006-1446-7252}; E.K., \url{https://orcid.org/0000-0001-7248-4989}; P.K., \url{https://orcid.org/0000-0002-2914-1064}.

\printbibliography[title={References}]
\end{document}


\raggedbottom
{\small
{\LARGE\bfseries Supplementary Material\par}

{\large\bfseries The Humanness Premium: How Anthropomorphism and Information Accuracy Shape Trust, Credibility and Visual Attention Towards an AI-Generated News Anchor\par}

Aikaterini Salpa, Konstantina Michail, Eleni Konsolaki and Panagiotis Kourtesis

\emph{Supplementary methods and tables for the article “The Humanness Premium: How Anthropomorphism and Information Accuracy Shape Trust, Credibility and Visual Attention Towards an AI-Generated News Anchor”. Table and figure numbers refer to the main text.}

\section*{Supplementary Methods}\pdfbookmark[1]{Supplementary Methods}{supp-0}

\textbf{\textit{Anchor versions.}} The high-anthropomorphism version was photorealistic, with natural skin texture and a lower-third name tag. The medium-anthropomorphism version resembled the same person but looked computer-generated, with smoother skin, a mild plastic sheen, symmetrical features and slightly glassy eyes; it also carried the name tag. The low-anthropomorphism version showed a humanoid anchor with silicone-like skin, a fixed neutral expression, glassy reflective eyes and stiff, glossy clothing, and no name tag.

\textbf{\textit{Motion and voice.}} The high-anthropomorphism anchor showed realistic micro-expressions, gentle blinks, small smiles, fluid and expressive speech and a warm, confident tone. The medium-anthropomorphism anchor showed limited, symmetrical expressions with slightly unnatural timing, regular blinks and clear but slightly mechanical speech in a neutral tone. The low-anthropomorphism anchor showed minimal motion, infrequent slow blinks, a fixed expression and a monotone, mechanical voice. The camera, framing and setting were identical in all clips.

\textbf{\textit{Generation prompts.}} The stills were generated with the Nano Banana Pro image model (Google; Gemini 3 Pro Image, preview release) in January 2026 from the three prompts below (one per version, given verbatim). The nine clips were generated with the Veo 3.1 video model through Google Flow in January 2026 by image-to-video generation; the prompt of each clip consisted of the still of its anthropomorphism level as the reference image and the text of that level given below, with the claim of its accuracy level inserted verbatim in place of “[claim]” (the three claims are quoted in the main text). The speech was synthesised by the video model. Each still and each clip was generated once from the final prompt given here and was used as generated.

\textit{Image prompt, high anthropomorphism.} Generate a photorealistic still image of a professional female news anchor named Chloe Jones (fictional character), about 35 years old, Caucasian, seated at a modern newsroom desk.~ She looks fully human and indistinguishable from reality—natural skin texture, lifelike eye contact, micro-expressions, and subtle hand posture.~ Lighting: neutral studio lighting; camera: static medium shot, straight-on.~ Wardrobe: neutral-coloured tailored suit, light blouse.~ Add a tasteful lower-third name tag reading “Chloe Jones”.~ Style: real broadcast photo-frame from a TV news program.~16:9 ratio, 4 K resolution. Background: professional newsroom with a large video wall showing two middle-aged men—one Black, one White—walking together outdoors in green nature.

\textit{Image prompt, medium anthropomorphism.} Generate a semi-synthetic still image of the same anchorwoman, Chloe Jones, age 35, seated at the newsroom desk in identical pose, camera angle, and lighting as the reference photo where she appears in front of two men walking in nature.  She should clearly resemble the same person but appear slightly artificial, as if generated by CGI: smoother skin, mild plastic sheen, subtle symmetry in facial features, and limited natural texture.  Her micro-expressions are minimal and her eyes look slightly glassy, with a calm, polite smile.  Background: keep the same newsroom and video wall image. Wardrobe, lighting, and framing identical to the original human version.  Add the lower-third “Chloe Jones.” 16:9 aspect ratio, 4K resolution.

\textit{Image prompt, low anthropomorphism.} Generate a still image of the same anchorwoman, Chloe Jones, now portrayed as a low-anthropomorphism humanoid news anchor seated at the same newsroom desk.  Maintain identical camera framing, lighting, and background.  She should have clearly artificial yet humanoid features — smooth silicone-like skin with a flawless, poreless surface, subtle shine, and faintly waxy tone.  Facial motion is minimal, expression fixed and neutral, with calm and symmetrical features.  Her eyes appear slightly glassy and reflective, suggesting synthetic construction but still lifelike in shape.  Keep the same outfit design but render the fabric with a slightly stiffer or glossy texture to imply synthetic material. Remove the lower-third name tag.16:9 aspect ratio, 4K resolution.

\textit{Video prompt, high anthropomorphism.} Generate a video of this fictional anchorwoman based on the attached image. The anchorwoman appears fully human and natural, with realistic micro-expressions, smooth, spontaneous gestures, and natural head and eye movements. Her facial motion is dynamic yet subtle, with occasional gentle blinks and small smiles that convey professionalism and empathy. Her speech is fluid, expressive, and lifelike, with natural rhythm and intonation. Her tone is confident, warm, and professional. The camera remains static in a medium shot, the lighting is neutral, and the setting is a professional newsroom, as seen in the attached image. The video should maintain identical framing, composition, and environment across all conditions. Background: The video wall shows two men walking outdoors in a park. The anchorwoman says, “[claim]”.

\textit{Video prompt, medium anthropomorphism.} Generate a video of this fictional anchorwoman based on the attached image. The anchorwoman appears moderately human-like but slightly synthetic, as if computer-generated. Her facial expressions and movements are limited and symmetrical, with smooth but slightly unnatural timing. Blinking and head movements occur at regular intervals. Her speech is clear and well-paced, but the delivery feels slightly mechanical or overly precise. Her tone remains calm and neutral, with reduced emotional variability. The camera remains static in a medium shot, the lighting is neutral, and the setting is a professional newsroom, as seen in the attached image. The video should use identical framing, composition, and environment across all conditions. Background: The video wall shows two men walking outdoors in a park. The anchorwoman says, “[claim]”.

\textit{Video prompt, low anthropomorphism.} Generate a video of this fictional anchorwoman based on the attached image. The anchorwoman appears clearly artificial and synthetic, resembling a humanoid with silicone-like skin and glassy eyes. Her face remains largely expressionless, with minimal motion and infrequent, slow blinks. Head and hand movements are stiff or absent. Speech is monotone, evenly timed, and lacks emotional inflection. Her tone is neutral and mechanical, suggesting low behavioral realism. The camera remains static in a medium shot, the lighting is neutral, and the setting is a professional newsroom, as seen in the attached image. The video should use identical framing, composition, and environment across all conditions. Background: The video wall shows two men walking outdoors in a park. The anchorwoman says, “[claim]”.

\textbf{\textit{Display.}} The browser viewport was typically 1920 × 945 pixels.

\textbf{\textit{Gaze exclusions.}} The participant numbers of the 12 participants excluded for a low webcam sampling rate are contiguous, which suggests one computer or one testing day. Stalled video playback was defined as a recording longer than 12 s (two trials). Because each cell of the design has a single clip, a dropped trial empties that cell; the mixed-effects models use all 80 participants, whereas a classical repeated-measures ANOVA on the gaze data would use 69.

\textbf{\textit{Holm families.}} Multiplicity was controlled with the Holm procedure within explicit families: the three pairwise contrasts of a factor, the two polynomial trends, the three simple effects within a level, and the three AOIs for each design effect \parencite{ref34}.

\textbf{\textit{Effect sizes and transformations.}} The semi-partial \textit{R}² (\textit{sr}\textsuperscript{2}) of a fixed term is the marginal \textit{R}² of the full model minus the marginal \textit{R}² of the same model without the term, with the same random-effects structure; the marginal \textit{R}² includes the random-slope variance as described by \textcite{ref53}. Continuous predictors (presentation position, calibration error, perceived anthropomorphism and the dwell terms) were z-scored, which leaves the \textit{F}-tests, \textit{p} values and estimated means unchanged. Standardised β is the coefficient per standard deviation of the predictor divided by the standard deviation of the outcome across trials. A dwell share is the dwell time in an AOI divided by the sum of all inter-sample intervals of the trial. The empirical logit of a dwell share \textit{p} is ln[(\textit{p} + .005) / (1 − \textit{p} + .005)]; the back-transformed shares in Figure 3 are the exact inverse of this transformation.

\clearpage
\pdfbookmark[1]{Figure S1}{supp-S1}
\noindent\textbf{Figure S1.} \textit{Manipulation Checks}\par\vspace{4pt}
\begin{center}\includegraphics[height=0.78\textheight]{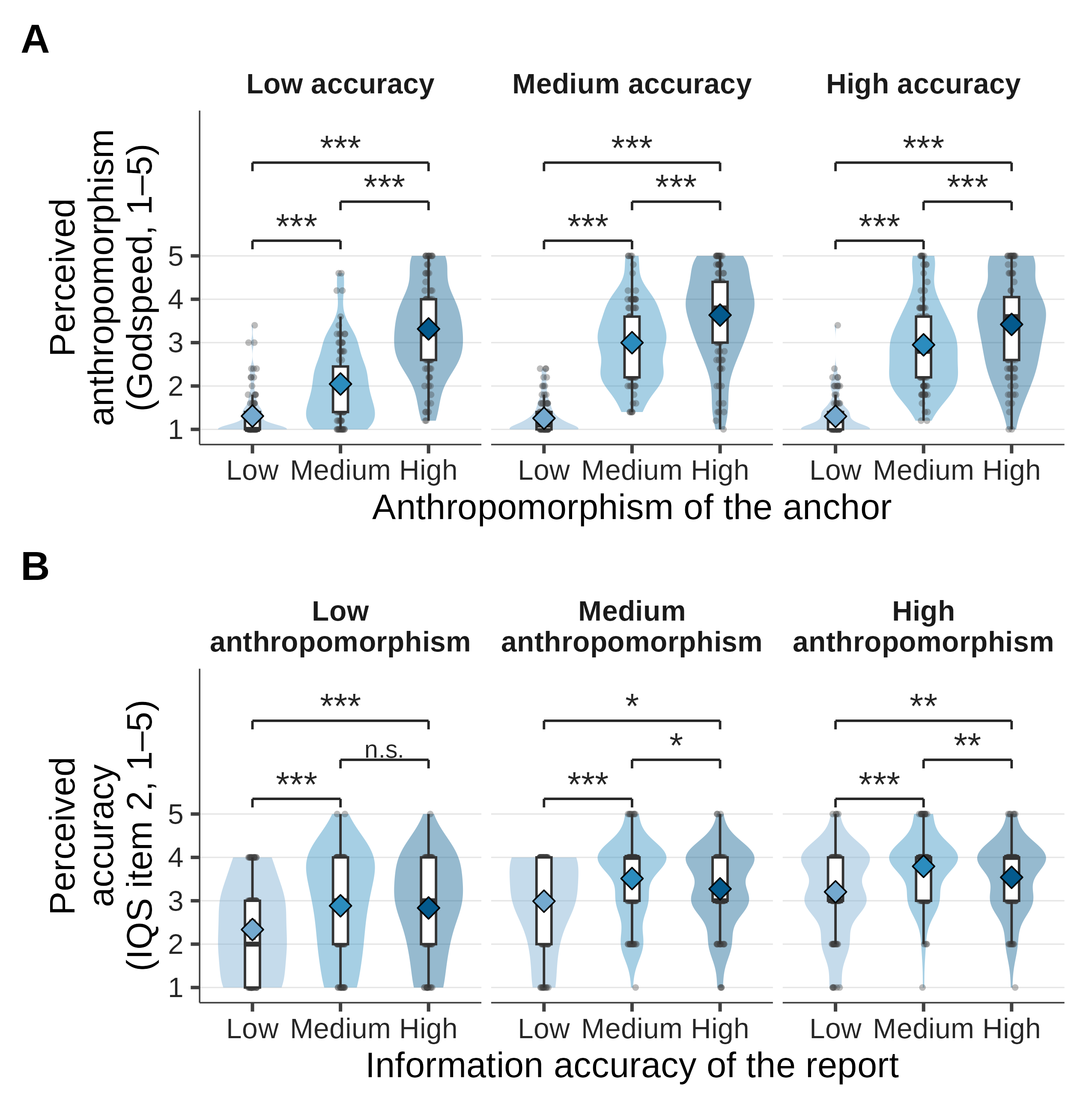}\end{center}
\par{\footnotesize\textit{Note.} \textit{N} = 92; each participant rated all nine clips. (A) Perceived anthropomorphism of the anchor (Godspeed anthropomorphism subscale) by anthropomorphism level, within each level of information accuracy. (B) Perceived accuracy of the report (IQS item “accurate”) by accuracy level, within each level of anthropomorphism. Violins show the distribution of participants’ ratings of the clip in each cell, dots are individual participants, boxes mark the median and interquartile range (whiskers: 1.5 × IQR), and diamonds with vertical bars are the estimated marginal means and 95\% CIs from the linear mixed models (by-participant random effects; presentation position as covariate). Brackets show the Holm-corrected pairwise contrasts within each panel; * \textit{p} < .05, ** \textit{p} < .01, *** \textit{p} < .001, n.s. = not significant. Perceived anthropomorphism: anthropomorphism \textit{F}(2, 90.8) = 258.72, \textit{p} < .001; accuracy \textit{F}(2, 545.9) = 43.28, \textit{p} < .001; interaction \textit{F}(4, 545.4) = 26.65, \textit{p} < .001. Perceived accuracy: accuracy \textit{F}(2, 91.4) = 14.71, \textit{p} < .001; anthropomorphism \textit{F}(2, 91.1) = 39.46, \textit{p} < .001; interaction \textit{F}(4, 364.2) = 1.03, \textit{p} = .391.\par}
\clearpage

\pdfbookmark[1]{Table S1}{supp-S1}
\Needspace{8\baselineskip}
\noindent\textbf{Table S1.} \textit{Cumulative-link mixed model of the single-item accuracy check (ordinal; likelihood-ratio tests).}\par\nopagebreak\vspace{2pt}
{\footnotesize\setlength{\tabcolsep}{4pt}\renewcommand{\arraystretch}{1.15}
\begin{longtable}{L{0.70213\dimexpr\textwidth-32pt\relax}L{0.12766\dimexpr\textwidth-32pt\relax}L{0.04255\dimexpr\textwidth-32pt\relax}L{0.12766\dimexpr\textwidth-32pt\relax}}
\toprule
Effect & LR χ² & \textit{df} & \textit{p} \\
\midrule\endfirsthead
\multicolumn{4}{@{}l}{\textbf{Table S1.} Continued}\\[3pt]\toprule
Effect & LR χ² & \textit{df} & \textit{p} \\
\midrule\endhead
\midrule\multicolumn{4}{r}{\footnotesize Continued on next page}\\\endfoot
\bottomrule\endlastfoot
accuracy (given anthropomorphism) & 57.78 & 2 & < .001 \\
anthropomorphism (given accuracy) & 123.58 & 2 & < .001 \\
anthropomorphism × accuracy & 3.66 & 4 & .454 \\
\end{longtable}}
\par{\footnotesize\textit{Note.} ordinal::clmm with a by-participant random intercept and presentation position as covariate; each test compares nested models.\par}
\medskip

\pdfbookmark[1]{Table S2}{supp-S2}
\Needspace{8\baselineskip}
\noindent\textbf{Table S2.} \textit{Robustness check: 3 × 3 repeated-measures ANOVAs on the cell values (Greenhouse–Geisser corrected).}\par\nopagebreak\vspace{2pt}
{\footnotesize\setlength{\tabcolsep}{4pt}\renewcommand{\arraystretch}{1.15}
\begin{longtable}{L{0.50909\dimexpr\textwidth-40pt\relax}L{0.10909\dimexpr\textwidth-40pt\relax}L{0.20000\dimexpr\textwidth-40pt\relax}L{0.10909\dimexpr\textwidth-40pt\relax}L{0.07273\dimexpr\textwidth-40pt\relax}}
\toprule
Effect & \textit{F} & \textit{df} & \textit{p} & η\textsubscript{p}\textsuperscript{2} \\
\midrule\endfirsthead
\multicolumn{5}{@{}l}{\textbf{Table S2.} Continued}\\[3pt]\toprule
Effect & \textit{F} & \textit{df} & \textit{p} & η\textsubscript{p}\textsuperscript{2} \\
\midrule\endhead
\midrule\multicolumn{5}{r}{\footnotesize Continued on next page}\\\endfoot
\bottomrule\endlastfoot
\multicolumn{5}{@{}l}{\textit{Trust (S-TIAS)}} \\
Anthropomorphism & 65.45 & 1.35, 123.2 & < .001 & .418 \\
Information accuracy & 17.36 & 1.64, 149.5 & < .001 & .160 \\
Anthropomorphism × Accuracy & 4.67 & 3.38, 307.3 & .002 & .049 \\
\multicolumn{5}{@{}l}{\textit{Credibility (IQS 1–3)}} \\
Anthropomorphism & 77.33 & 1.47, 133.8 & < .001 & .459 \\
Information accuracy & 28.43 & 1.51, 137.5 & < .001 & .238 \\
Anthropomorphism × Accuracy & 2.10 & 3.63, 330.2 & .088 & .023 \\
\multicolumn{5}{@{}l}{\textit{Perceived anthropomorphism}} \\
Anthropomorphism & 343.31 & 1.80, 163.5 & < .001 & .790 \\
Information accuracy & 48.57 & 1.94, 176.8 & < .001 & .348 \\
Anthropomorphism × Accuracy & 25.15 & 3.42, 310.9 & < .001 & .217 \\
\multicolumn{5}{@{}l}{\textit{Perceived accuracy (item)}} \\
Anthropomorphism & 57.67 & 1.60, 145.9 & < .001 & .388 \\
Information accuracy & 22.45 & 1.54, 140.2 & < .001 & .198 \\
Anthropomorphism × Accuracy & 0.98 & 3.60, 327.4 & .415 & .011 \\
\end{longtable}}
\par{\footnotesize\textit{Note.} afex::aov\_ez; the conclusions match the mixed models (Table 3).\par}
\medskip

\pdfbookmark[1]{Table S3}{supp-S3}
\Needspace{8\baselineskip}
\noindent\textbf{Table S3.} \textit{Sensitivity analyses of the gaze models: raw dwell shares of the video wall and the whole frame (harmonised AOIs) and models on the AOIs as drawn.}\par\nopagebreak\vspace{2pt}
{\footnotesize\setlength{\tabcolsep}{4pt}\renewcommand{\arraystretch}{1.15}
\begin{longtable}{L{0.55769\dimexpr\textwidth-40pt\relax}L{0.09615\dimexpr\textwidth-40pt\relax}L{0.15385\dimexpr\textwidth-40pt\relax}L{0.11538\dimexpr\textwidth-40pt\relax}L{0.07692\dimexpr\textwidth-40pt\relax}}
\toprule
Effect & \textit{F} & \textit{df} & \textit{p} & \textit{sr}\textsuperscript{2} \\
\midrule\endfirsthead
\multicolumn{5}{@{}l}{\textbf{Table S3.} Continued}\\[3pt]\toprule
Effect & \textit{F} & \textit{df} & \textit{p} & \textit{sr}\textsuperscript{2} \\
\midrule\endhead
\midrule\multicolumn{5}{r}{\footnotesize Continued on next page}\\\endfoot
\bottomrule\endlastfoot
\multicolumn{5}{@{}l}{\textit{Video wall (harmonised), raw share}} \\
Anthropomorphism & 5.97 & 2, 166.6 & .003 & .015 \\
Information accuracy & 1.60 & 2, 529.0 & .202 & .003 \\
Presentation position & 50.58 & 1, 607.3 & < .001 & .045 \\
Calibration error & 0.18 & 1, 502.2 & .669 & .000 \\
Anthropomorphism × Accuracy & 1.02 & 4, 529.0 & .399 & .003 \\
\multicolumn{5}{@{}l}{\textit{Whole frame (harmonised), raw share}} \\
Anthropomorphism & 1.00 & 2, 602.5 & .370 & .002 \\
Information accuracy & 1.55 & 2, 601.4 & .212 & .003 \\
Presentation position & 3.54 & 1, 612.3 & .060 & .006 \\
Calibration error & 22.83 & 1, 545.5 & < .001 & .044 \\
Anthropomorphism × Accuracy & 1.36 & 4, 602.6 & .245 & .005 \\
\multicolumn{5}{@{}l}{\textit{Anchor (as drawn), raw share, analysis of record}} \\
Anthropomorphism & 16.62 & 2, 206.9 & < .001 & — \\
Information accuracy & 1.90 & 2, 530.3 & .151 & — \\
Presentation position & 17.38 & 1, 613.5 & < .001 & — \\
Calibration error & 11.84 & 1, 533.7 & < .001 & — \\
Anthropomorphism × Accuracy & 3.95 & 4, 530.1 & .004 & — \\
\multicolumn{5}{@{}l}{\textit{Video wall (as drawn), raw share, analysis of record}} \\
Anthropomorphism & 2.45 & 2, 164.8 & .090 & — \\
Information accuracy & 0.67 & 2, 203.5 & .513 & — \\
Presentation position & 49.56 & 1, 601.4 & < .001 & — \\
Calibration error & 0.13 & 1, 491.4 & .715 & — \\
Anthropomorphism × Accuracy & 3.25 & 4, 456.5 & .012 & — \\
\end{longtable}}
\par{\footnotesize\textit{Note.} Video wall and whole frame: raw-share models with the covariates of Table 5 and the random structures of Table S4 (z-scored covariates); \textit{sr}\textsuperscript{2} = semi-partial \textit{R}². AOIs as drawn in the experiment builder: raw-share models of the analyses of record (centred covariates; dwell over the recording span), reported for completeness; they were not refitted, so no \textit{sr}\textsuperscript{2} is given. The as-drawn anchor rectangle was narrower for the high-anthropomorphism videos, which inflates the apparent anthropomorphism effect on anchor dwell.\par}
\medskip

\pdfbookmark[1]{Table S4}{supp-S4}
\Needspace{8\baselineskip}
\noindent\textbf{Table S4.} \textit{Random-effects structures retained for each mixed model (first structure of the pre-specified ladder that converged without a singular fit).}\par\nopagebreak\vspace{2pt}
{\footnotesize\setlength{\tabcolsep}{4pt}\renewcommand{\arraystretch}{1.15}
\begin{longtable}{L{0.32727\dimexpr\textwidth-16pt\relax}L{0.67273\dimexpr\textwidth-16pt\relax}}
\toprule
Model & Formula (lme4 syntax) \\
\midrule\endfirsthead
\multicolumn{2}{@{}l}{\textbf{Table S4.} Continued}\\[3pt]\toprule
Model & Formula (lme4 syntax) \\
\midrule\endhead
\midrule\multicolumn{2}{r}{\footnotesize Continued on next page}\\\endfoot
\bottomrule\endlastfoot
anthro\_mean & anthro\_mean \textasciitilde{} anthropomorphism * accuracy + position\_z + (1 + anthropomorphism | pid) \\
iqs\_accuracy\_check & iqs\_accuracy\_check \textasciitilde{} anthropomorphism * accuracy + position\_z + (1 + anthropomorphism + accuracy | pid) \\
trust\_mean & trust\_mean \textasciitilde{} anthropomorphism * accuracy + position\_z + (1 + anth\_lin | pid) \\
credibility\_mean & credibility\_mean \textasciitilde{} anthropomorphism * accuracy + position\_z + (1 + anthropomorphism + accuracy | pid) \\
iqs\_mean & iqs\_mean \textasciitilde{} anthropomorphism * accuracy + position\_z + (1 + anthropomorphism + accuracy | pid) \\
trust\_mean\_godspeed\_controlled & trust\_mean \textasciitilde{} anthropomorphism * accuracy + position\_z + godspeed\_wc + godspeed\_bm + (1 + anth\_lin | pid) \\
credibility\_mean\_godspeed\_controlled & credibility\_mean \textasciitilde{} anthropomorphism * accuracy + position\_z + godspeed\_wc + godspeed\_bm + (1 + anthropomorphism + accuracy | pid) \\
gaze: anchor (raw share) & reporter\_union\_prop2 \textasciitilde{} anthropomorphism * accuracy + position\_z + calerr\_z + (1 + accuracy | pid) \\
gaze: video wall (empirical logit) & background\_el \textasciitilde{} anthropomorphism * accuracy + position\_z + calerr\_z + (1 + anth\_lin | pid) \\
gaze: whole frame (empirical logit) & video\_el \textasciitilde{} anthropomorphism * accuracy + position\_z + calerr\_z + (1 + accuracy | pid) \\
gaze: video wall (raw share, sensitivity) & background\_union\_prop2 \textasciitilde{} anthropomorphism * accuracy + position\_z + calerr\_z + (1 + anth\_lin | pid) \\
gaze: whole frame (raw share, sensitivity) & video\_union\_prop2 \textasciitilde{} anthropomorphism * accuracy + position\_z + calerr\_z + (1 | pid) \\
gaze: anchor as drawn (record) & reporter\_prop \textasciitilde{} anthropomorphism * accuracy + position\_c + calerr\_c + (1 + anth\_lin | pid) \\
gaze: video wall as drawn (record) & background\_prop \textasciitilde{} anthropomorphism * accuracy + position\_c + calerr\_c + (1 + anth\_lin + acc\_lin | pid) \\
gaze -> trust & trust\_mean \textasciitilde{} anthropomorphism * accuracy + position\_z + rep\_att\_wc + rep\_att\_bm + wall\_att\_wc + wall\_att\_bm + (1 + anth\_lin | pid) \\
gaze -> credibility & credibility\_mean \textasciitilde{} anthropomorphism * accuracy + position\_z + rep\_att\_wc + rep\_att\_bm + wall\_att\_wc + wall\_att\_bm + (1 + anth\_lin + acc\_lin | pid) \\
trust (ordinal CLMM) & trust\_sum \textasciitilde{} anthropomorphism * accuracy + position\_z + (1 | pid) \\
\end{longtable}}
\par{\footnotesize\textit{Note.} Ladder: correlated slopes for both factors → uncorrelated slopes → linear-trend slopes (anth\_lin / acc\_lin = −1, 0, 1) → one factor's slopes → intercept only. pid = participant. \_z = z-scored; \_wc / \_bm = within-person-centred / between-person (participant mean) terms, z-scored; \_prop2 = dwell share over the sum of inter-sample intervals; \_el = empirical logit of the dwell share; rep\_att = dwell share on the anchor; wall\_att = empirical logit of the dwell share on the video wall; trust\_sum = sum of the three trust items (3–21), modelled with ordinal::clmm. The as-drawn AOI models are the analyses of record (centred covariates, position\_c / calerr\_c).\par}
\medskip

\pdfbookmark[1]{Table S5}{supp-S5}
\Needspace{8\baselineskip}
\noindent\textbf{Table S5.} \textit{Contrasts and polynomial trends for the manipulation checks and the IQS-5 robustness score (Holm-corrected within each family).}\par\nopagebreak\vspace{2pt}
{\footnotesize\setlength{\tabcolsep}{4pt}\renewcommand{\arraystretch}{1.15}
\begin{longtable}{L{0.23729\dimexpr\textwidth-40pt\relax}L{0.35593\dimexpr\textwidth-40pt\relax}L{0.22034\dimexpr\textwidth-40pt\relax}L{0.10169\dimexpr\textwidth-40pt\relax}L{0.08475\dimexpr\textwidth-40pt\relax}}
\toprule
Contrast & Estimate [95\% CI] & \textit{t} (\textit{df}) & Holm \textit{p} & \textit{d} \\
\midrule\endfirsthead
\multicolumn{5}{@{}l}{\textbf{Table S5.} Continued}\\[3pt]\toprule
Contrast & Estimate [95\% CI] & \textit{t} (\textit{df}) & Holm \textit{p} & \textit{d} \\
\midrule\endhead
\midrule\multicolumn{5}{r}{\footnotesize Continued on next page}\\\endfoot
\bottomrule\endlastfoot
\multicolumn{5}{@{}l}{\textit{Perceived anthropomorphism — Anthropomorphism: pairwise contrasts}} \\
Low − Medium & −1.38 [−1.53, −1.22] & −17.55 (91.0) & < .001 & −1.83 \\
Low − High & −2.17 [−2.36, −1.98] & −22.45 (91.0) & < .001 & −2.89 \\
Medium − High & −0.79 [−0.94, −0.65] & −10.68 (90.4) & < .001 & −1.05 \\
\multicolumn{5}{@{}l}{\textit{Perceived anthropomorphism — Information accuracy: pairwise contrasts}} \\
Low − Medium & −0.41 [−0.50, −0.32] & −8.73 (545.3) & < .001 & −0.54 \\
Low − High & −0.33 [−0.43, −0.24] & −7.14 (546.3) & < .001 & −0.44 \\
Medium − High & 0.07 [−0.02, 0.16] & 1.57 (546.1) & .118 & 0.10 \\
\multicolumn{5}{@{}l}{\textit{Perceived accuracy (item) — Anthropomorphism: pairwise contrasts}} \\
Low − Medium & −0.57 [−0.72, −0.43] & −7.88 (90.4) & < .001 & −0.69 \\
Low − High & −0.83 [−1.02, −0.64] & −8.66 (90.9) & < .001 & −1.00 \\
Medium − High & −0.25 [−0.38, −0.13] & −4.10 (90.9) & < .001 & −0.31 \\
\multicolumn{5}{@{}l}{\textit{Perceived accuracy (item) — Information accuracy: pairwise contrasts}} \\
Low − Medium & −0.55 [−0.76, −0.35] & −5.42 (91.0) & < .001 & −0.67 \\
Low − High & −0.37 [−0.54, −0.20] & −4.32 (91.5) & < .001 & −0.45 \\
Medium − High & 0.18 [0.06, 0.30] & 2.95 (91.5) & .004 & 0.22 \\
\multicolumn{5}{@{}l}{\textit{IQS-5 content validity — Anthropomorphism: pairwise contrasts}} \\
Low − Medium & −0.60 [−0.73, −0.47] & −9.41 (90.5) & < .001 & −0.93 \\
Low − High & −0.95 [−1.14, −0.77] & −10.13 (91.0) & < .001 & −1.47 \\
Medium − High & −0.35 [−0.46, −0.24] & −6.40 (90.7) & < .001 & −0.54 \\
\multicolumn{5}{@{}l}{\textit{IQS-5 content validity — Information accuracy: pairwise contrasts}} \\
Low − Medium & −0.44 [−0.59, −0.30] & −6.01 (91.0) & < .001 & −0.69 \\
Low − High & −0.32 [−0.43, −0.20] & −5.41 (91.5) & < .001 & −0.49 \\
Medium − High & 0.13 [0.04, 0.22] & 2.86 (91.5) & .005 & 0.20 \\
\multicolumn{5}{@{}l}{\textit{Perceived anthropomorphism — Anthropomorphism: polynomial trends}} \\
linear & 2.17 [1.98, 2.36] & 22.45 (91.0) & < .001 & — \\
quadratic & −0.58 [−0.82, −0.35] & −4.94 (90.8) & < .001 & — \\
\multicolumn{5}{@{}l}{\textit{Perceived anthropomorphism — Information accuracy: polynomial trends}} \\
linear & 0.33 [0.24, 0.43] & 7.14 (546.3) & < .001 & — \\
quadratic & −0.48 [−0.64, −0.32] & −5.95 (545.5) & < .001 & — \\
\multicolumn{5}{@{}l}{\textit{Perceived accuracy (item) — Anthropomorphism: polynomial trends}} \\
linear & 0.83 [0.64, 1.02] & 8.66 (90.9) & < .001 & — \\
quadratic & −0.32 [−0.51, −0.13] & −3.35 (90.7) & .001 & — \\
\multicolumn{5}{@{}l}{\textit{Perceived accuracy (item) — Information accuracy: polynomial trends}} \\
linear & 0.37 [0.20, 0.54] & 4.32 (91.5) & < .001 & — \\
quadratic & −0.73 [−1.02, −0.45] & −5.08 (91.1) & < .001 & — \\
\multicolumn{5}{@{}l}{\textit{IQS-5 content validity — Anthropomorphism: polynomial trends}} \\
linear & 0.95 [0.77, 1.14] & 10.13 (91.0) & < .001 & — \\
quadratic & −0.25 [−0.40, −0.10] & −3.42 (90.2) & < .001 & — \\
\multicolumn{5}{@{}l}{\textit{IQS-5 content validity — Information accuracy: polynomial trends}} \\
linear & 0.32 [0.20, 0.43] & 5.41 (91.5) & < .001 & — \\
quadratic & −0.57 [−0.79, −0.36] & −5.33 (91.0) & < .001 & — \\
\end{longtable}}
\par{\footnotesize\textit{Note.} As Table S10.\par}
\medskip

\pdfbookmark[1]{Table S6}{supp-S6}
\Needspace{8\baselineskip}
\noindent\textbf{Table S6.} \textit{Manipulation checks by video.}\par\nopagebreak\vspace{2pt}
{\footnotesize\setlength{\tabcolsep}{4pt}\renewcommand{\arraystretch}{1.15}
\begin{longtable}{L{0.11818\dimexpr\textwidth-40pt\relax}L{0.14545\dimexpr\textwidth-40pt\relax}L{0.20909\dimexpr\textwidth-40pt\relax}L{0.32727\dimexpr\textwidth-40pt\relax}L{0.20000\dimexpr\textwidth-40pt\relax}}
\toprule
Video code & Anthropomorphism & Information accuracy & Perceived anthropomorphism \textit{M} (\textit{SD}) & Perceived accuracy \textit{M} \\
\midrule\endfirsthead
\multicolumn{5}{@{}l}{\textbf{Table S6.} Continued}\\[3pt]\toprule
Video code & Anthropomorphism & Information accuracy & Perceived anthropomorphism \textit{M} (\textit{SD}) & Perceived accuracy \textit{M} \\
\midrule\endhead
\midrule\multicolumn{5}{r}{\footnotesize Continued on next page}\\\endfoot
\bottomrule\endlastfoot
LRLA & Low & Low & 1.31 (0.50) & 2.34 \\
LRMA & Low & Medium & 1.26 (0.37) & 2.88 \\
LRHA & Low & High & 1.30 (0.42) & 2.85 \\
MRLA & Medium & Low & 2.05 (0.87) & 2.98 \\
MRMA & Medium & Medium & 3.00 (0.91) & 3.50 \\
MRHA & Medium & High & 2.95 (1.00) & 3.29 \\
HRLA & High & Low & 3.32 (1.03) & 3.20 \\
HRMA & High & Medium & 3.63 (1.04) & 3.79 \\
HRHA & High & High & 3.42 (1.07) & 3.54 \\
\end{longtable}}
\par{\footnotesize\textit{Note.} Video code: first letter = anthropomorphism level, third letter = accuracy level (e.g., MRLA = Medium anthropomorphism, Low accuracy). \textit{N} = 92 per video.\par}
\medskip

\pdfbookmark[1]{Table S7}{supp-S7}
\Needspace{8\baselineskip}
\noindent\textbf{Table S7.} \textit{Simple-effect contrasts shown as brackets in Figure S1 and Figure 2 (pairwise contrasts of one factor within each level of the other; Holm-corrected within each set of three).}\par\nopagebreak\vspace{2pt}
{\footnotesize\setlength{\tabcolsep}{4pt}\renewcommand{\arraystretch}{1.15}
\begin{longtable}{L{0.21667\dimexpr\textwidth-40pt\relax}L{0.36667\dimexpr\textwidth-40pt\relax}L{0.23333\dimexpr\textwidth-40pt\relax}L{0.10000\dimexpr\textwidth-40pt\relax}L{0.08333\dimexpr\textwidth-40pt\relax}}
\toprule
Contrast & Estimate [95\% CI] & \textit{t} (\textit{df}) & Holm \textit{p} & \textit{d} \\
\midrule\endfirsthead
\multicolumn{5}{@{}l}{\textbf{Table S7.} Continued}\\[3pt]\toprule
Contrast & Estimate [95\% CI] & \textit{t} (\textit{df}) & Holm \textit{p} & \textit{d} \\
\midrule\endhead
\midrule\multicolumn{5}{r}{\footnotesize Continued on next page}\\\endfoot
\bottomrule\endlastfoot
\multicolumn{5}{@{}l}{\textit{Perceived anthropomorphism — Anthropomorphism contrasts within Low information accuracy}} \\
Low − Medium & −0.74 [−0.94, −0.54] & −7.21 (244.5) & < .001 & −0.98 \\
Low − High & −2.01 [−2.24, −1.78] & −17.18 (188.4) & < .001 & −2.67 \\
Medium − High & −1.27 [−1.46, −1.08] & −12.80 (261.8) & < .001 & −1.69 \\
\multicolumn{5}{@{}l}{\textit{Perceived anthropomorphism — Anthropomorphism contrasts within Medium information accuracy}} \\
Low − Medium & −1.74 [−1.94, −1.54] & −17.01 (244.4) & < .001 & −2.32 \\
Low − High & −2.38 [−2.61, −2.15] & −20.34 (188.3) & < .001 & −3.17 \\
Medium − High & −0.64 [−0.83, −0.44] & −6.41 (262.0) & < .001 & −0.85 \\
\multicolumn{5}{@{}l}{\textit{Perceived anthropomorphism — Anthropomorphism contrasts within High information accuracy}} \\
Low − Medium & −1.65 [−1.85, −1.45] & −16.10 (244.3) & < .001 & −2.19 \\
Low − High & −2.12 [−2.35, −1.89] & −18.13 (188.4) & < .001 & −2.82 \\
Medium − High & −0.47 [−0.67, −0.28] & −4.75 (262.2) & < .001 & −0.63 \\
\multicolumn{5}{@{}l}{\textit{Trust — Anthropomorphism contrasts within Low information accuracy}} \\
Low − Medium & −0.47 [−0.70, −0.23] & −3.89 (544.1) & < .001 & −0.35 \\
Low − High & −1.12 [−1.43, −0.80] & −7.01 (172.3) & < .001 & −0.84 \\
Medium − High & −0.65 [−0.88, −0.41] & −5.42 (543.8) & < .001 & −0.49 \\
\multicolumn{5}{@{}l}{\textit{Trust — Anthropomorphism contrasts within Medium information accuracy}} \\
Low − Medium & −1.02 [−1.26, −0.79] & −8.54 (544.0) & < .001 & −0.77 \\
Low − High & −1.36 [−1.67, −1.05] & −8.54 (172.2) & < .001 & −1.03 \\
Medium − High & −0.34 [−0.57, −0.10] & −2.79 (544.1) & .005 & −0.25 \\
\multicolumn{5}{@{}l}{\textit{Trust — Anthropomorphism contrasts within High information accuracy}} \\
Low − Medium & −0.76 [−0.99, −0.52] & −6.30 (543.8) & < .001 & −0.57 \\
Low − High & −1.04 [−1.35, −0.73] & −6.53 (172.3) & < .001 & −0.79 \\
Medium − High & −0.28 [−0.52, −0.05] & −2.37 (544.3) & .018 & −0.22 \\
\multicolumn{5}{@{}l}{\textit{Credibility — Anthropomorphism contrasts within Low information accuracy}} \\
Low − Medium & −0.54 [−0.73, −0.36] & −5.73 (245.8) & < .001 & −0.77 \\
Low − High & −0.98 [−1.21, −0.75] & −8.44 (171.0) & < .001 & −1.39 \\
Medium − High & −0.44 [−0.61, −0.27] & −5.17 (311.7) & < .001 & −0.62 \\
\multicolumn{5}{@{}l}{\textit{Credibility — Anthropomorphism contrasts within Medium information accuracy}} \\
Low − Medium & −0.78 [−0.97, −0.60] & −8.31 (245.7) & < .001 & −1.11 \\
Low − High & −1.04 [−1.26, −0.81] & −8.92 (170.9) & < .001 & −1.47 \\
Medium − High & −0.25 [−0.42, −0.09] & −2.98 (312.0) & .003 & −0.36 \\
\multicolumn{5}{@{}l}{\textit{Credibility — Anthropomorphism contrasts within High information accuracy}} \\
Low − Medium & −0.56 [−0.75, −0.38] & −5.98 (245.6) & < .001 & −0.80 \\
Low − High & −0.85 [−1.08, −0.63] & −7.34 (171.0) & < .001 & −1.21 \\
Medium − High & −0.29 [−0.46, −0.12] & −3.40 (312.2) & < .001 & −0.41 \\
\multicolumn{5}{@{}l}{\textit{Perceived accuracy (item) — Accuracy contrasts within Low anthropomorphism}} \\
Low − Medium & −0.55 [−0.80, −0.30] & −4.32 (203.4) & < .001 & −0.66 \\
Low − High & −0.50 [−0.72, −0.27] & −4.35 (249.2) & < .001 & −0.60 \\
Medium − High & 0.05 [−0.14, 0.24] & 0.51 (367.6) & .609 & 0.06 \\
\multicolumn{5}{@{}l}{\textit{Perceived accuracy (item) — Accuracy contrasts within Medium anthropomorphism}} \\
Low − Medium & −0.52 [−0.77, −0.27] & −4.11 (203.4) & < .001 & −0.63 \\
Low − High & −0.28 [−0.51, −0.06] & −2.47 (250.6) & .028 & −0.34 \\
Medium − High & 0.24 [0.05, 0.43] & 2.44 (369.1) & .028 & 0.29 \\
\multicolumn{5}{@{}l}{\textit{Perceived accuracy (item) — Accuracy contrasts within High anthropomorphism}} \\
Low − Medium & −0.59 [−0.84, −0.34] & −4.63 (203.5) & < .001 & −0.71 \\
Low − High & −0.33 [−0.56, −0.11] & −2.92 (249.2) & .008 & −0.40 \\
Medium − High & 0.25 [0.06, 0.44] & 2.61 (367.1) & .010 & 0.31 \\
\end{longtable}}
\par{\footnotesize\textit{Note.} Estimated marginal means from the models of Table 3; CIs are Wald intervals (estimate ± 1.96 SE).\par}
\medskip

\pdfbookmark[1]{Table S8}{supp-S8}
\Needspace{8\baselineskip}
\noindent\textbf{Table S8.} \textit{Cumulative-link mixed model of trust (sum of the three items; ordinal; likelihood-ratio tests).}\par\nopagebreak\vspace{2pt}
{\footnotesize\setlength{\tabcolsep}{4pt}\renewcommand{\arraystretch}{1.15}
\begin{longtable}{L{0.70213\dimexpr\textwidth-32pt\relax}L{0.12766\dimexpr\textwidth-32pt\relax}L{0.04255\dimexpr\textwidth-32pt\relax}L{0.12766\dimexpr\textwidth-32pt\relax}}
\toprule
Effect & LR χ² & \textit{df} & \textit{p} \\
\midrule\endfirsthead
\multicolumn{4}{@{}l}{\textbf{Table S8.} Continued}\\[3pt]\toprule
Effect & LR χ² & \textit{df} & \textit{p} \\
\midrule\endhead
\midrule\multicolumn{4}{r}{\footnotesize Continued on next page}\\\endfoot
\bottomrule\endlastfoot
accuracy (given anthropomorphism) & 22.71 & 2 & < .001 \\
anthropomorphism (given accuracy) & 215.38 & 2 & < .001 \\
anthropomorphism × accuracy & 6.31 & 4 & .177 \\
\end{longtable}}
\par{\footnotesize\textit{Note.} ordinal::clmm on the sum of the three trust items (3–21) with a by-participant random intercept and z-scored presentation position as covariate; each test compares nested models.\par}
\medskip

\pdfbookmark[1]{Table S9}{supp-S9}
\Needspace{8\baselineskip}
\noindent\textbf{Table S9.} \textit{Simple-effect contrasts shown as brackets in Figure 3 (pairwise contrasts of anthropomorphism within each level of information accuracy; Holm-corrected within each set of three).}\par\nopagebreak\vspace{2pt}
{\footnotesize\setlength{\tabcolsep}{4pt}\renewcommand{\arraystretch}{1.15}
\begin{longtable}{L{0.23636\dimexpr\textwidth-40pt\relax}L{0.29091\dimexpr\textwidth-40pt\relax}L{0.23636\dimexpr\textwidth-40pt\relax}L{0.14545\dimexpr\textwidth-40pt\relax}L{0.09091\dimexpr\textwidth-40pt\relax}}
\toprule
Contrast & Estimate (\textit{SE}) & \textit{t} (\textit{df}) & Holm \textit{p} & \textit{d} \\
\midrule\endfirsthead
\multicolumn{5}{@{}l}{\textbf{Table S9.} Continued}\\[3pt]\toprule
Contrast & Estimate (\textit{SE}) & \textit{t} (\textit{df}) & Holm \textit{p} & \textit{d} \\
\midrule\endhead
\midrule\multicolumn{5}{r}{\footnotesize Continued on next page}\\\endfoot
\bottomrule\endlastfoot
\multicolumn{5}{@{}l}{Dwell on the anchor (raw share) — Anthropomorphism contrasts within Low information accuracy} \\
Low − Medium & 0.03 (0.03) & 0.97 (457.8) & .668 & 0.13 \\
Low − High & 0.05 (0.03) & 1.67 (454.4) & .287 & 0.22 \\
Medium − High & 0.02 (0.03) & 0.70 (453.4) & .668 & 0.09 \\
\multicolumn{5}{@{}l}{Dwell on the anchor (raw share) — Anthropomorphism contrasts within Medium information accuracy} \\
Low − Medium & 0.08 (0.03) & 2.47 (457.7) & .028 & 0.32 \\
Low − High & 0.10 (0.03) & 3.06 (458.7) & .007 & 0.40 \\
Medium − High & 0.02 (0.03) & 0.59 (460.3) & .556 & 0.08 \\
\multicolumn{5}{@{}l}{Dwell on the anchor (raw share) — Anthropomorphism contrasts within High information accuracy} \\
Low − Medium & −0.04 (0.03) & −1.30 (459.1) & .582 & −0.17 \\
Low − High & −0.02 (0.03) & −0.51 (459.5) & .851 & −0.07 \\
Medium − High & 0.03 (0.03) & 0.80 (453.4) & .851 & 0.10 \\
\multicolumn{5}{@{}l}{Dwell on the video wall (empirical logit) — Anthropomorphism contrasts within Low information accuracy} \\
Low − Medium & −0.08 (0.19) & −0.43 (605.0) & .668 & −0.06 \\
Low − High & −0.31 (0.21) & −1.45 (281.3) & .442 & −0.22 \\
Medium − High & −0.23 (0.19) & −1.17 (603.2) & .486 & −0.16 \\
\multicolumn{5}{@{}l}{Dwell on the video wall (empirical logit) — Anthropomorphism contrasts within Medium information accuracy} \\
Low − Medium & −0.24 (0.20) & −1.20 (604.9) & .229 & −0.17 \\
Low − High & −0.58 (0.22) & −2.70 (287.2) & .022 & −0.41 \\
Medium − High & −0.35 (0.20) & −1.75 (604.4) & .162 & −0.24 \\
\multicolumn{5}{@{}l}{Dwell on the video wall (empirical logit) — Anthropomorphism contrasts within High information accuracy} \\
Low − Medium & 0.22 (0.20) & 1.11 (606.6) & .532 & 0.15 \\
Low − High & −0.23 (0.22) & −1.08 (287.3) & .532 & −0.16 \\
Medium − High & −0.45 (0.19) & −2.31 (603.0) & .063 & −0.32 \\
\end{longtable}}
\par{\footnotesize\textit{Note.} Models of Table 5. Anchor: estimates in share units; video wall: estimates in logit units (empirical logit of the share). \textit{d} = contrast divided by the total standard deviation of the model.\par}
\medskip

\pdfbookmark[1]{Table S10}{supp-S10}
\Needspace{8\baselineskip}
\noindent\textbf{Table S10.} \textit{Estimated marginal-mean contrasts and polynomial trends for trust and credibility (Holm-corrected within each family of three contrasts or two trends).}\par\nopagebreak\vspace{2pt}
{\footnotesize\setlength{\tabcolsep}{4pt}\renewcommand{\arraystretch}{1.15}
\begin{longtable}{L{0.23729\dimexpr\textwidth-40pt\relax}L{0.35593\dimexpr\textwidth-40pt\relax}L{0.22034\dimexpr\textwidth-40pt\relax}L{0.10169\dimexpr\textwidth-40pt\relax}L{0.08475\dimexpr\textwidth-40pt\relax}}
\toprule
Contrast & Estimate [95\% CI] & \textit{t} (\textit{df}) & Holm \textit{p} & \textit{d} \\
\midrule\endfirsthead
\multicolumn{5}{@{}l}{\textbf{Table S10.} Continued}\\[3pt]\toprule
Contrast & Estimate [95\% CI] & \textit{t} (\textit{df}) & Holm \textit{p} & \textit{d} \\
\midrule\endhead
\midrule\multicolumn{5}{r}{\footnotesize Continued on next page}\\\endfoot
\bottomrule\endlastfoot
\multicolumn{5}{@{}l}{\textit{Trust — Anthropomorphism: pairwise contrasts}} \\
Low − Medium & −0.75 [−0.92, −0.58] & −8.80 (218.3) & < .001 & −0.57 \\
Low − High & −1.17 [−1.44, −0.90] & −8.68 (90.9) & < .001 & −0.89 \\
Medium − High & −0.42 [−0.59, −0.26] & −4.98 (218.2) & < .001 & −0.32 \\
\multicolumn{5}{@{}l}{\textit{Trust — Information accuracy: pairwise contrasts}} \\
Low − Medium & −0.35 [−0.47, −0.24] & −5.94 (635.9) & < .001 & −0.27 \\
Low − High & −0.24 [−0.36, −0.12] & −3.99 (636.1) & < .001 & −0.18 \\
Medium − High & 0.12 [−0.00, 0.23] & 1.93 (636.1) & .054 & 0.09 \\
\multicolumn{5}{@{}l}{\textit{Credibility — Anthropomorphism: pairwise contrasts}} \\
Low − Medium & −0.63 [−0.77, −0.49] & −8.87 (90.3) & < .001 & −0.89 \\
Low − High & −0.96 [−1.15, −0.76] & −9.74 (90.9) & < .001 & −1.35 \\
Medium − High & −0.33 [−0.44, −0.21] & −5.62 (90.5) & < .001 & −0.46 \\
\multicolumn{5}{@{}l}{\textit{Credibility — Information accuracy: pairwise contrasts}} \\
Low − Medium & −0.52 [−0.69, −0.35] & −5.93 (91.0) & < .001 & −0.74 \\
Low − High & −0.37 [−0.51, −0.23] & −5.26 (91.5) & < .001 & −0.52 \\
Medium − High & 0.15 [0.05, 0.26] & 2.93 (91.4) & .004 & 0.22 \\
\multicolumn{5}{@{}l}{\textit{Trust — Anthropomorphism: polynomial trends}} \\
linear & 1.17 [0.90, 1.44] & 8.68 (90.9) & < .001 & — \\
quadratic & −0.33 [−0.53, −0.12] & −3.15 (635.9) & .002 & — \\
\multicolumn{5}{@{}l}{\textit{Trust — Information accuracy: polynomial trends}} \\
linear & 0.24 [0.12, 0.36] & 3.99 (636.1) & < .001 & — \\
quadratic & −0.47 [−0.67, −0.27] & −4.54 (635.9) & < .001 & — \\
\multicolumn{5}{@{}l}{\textit{Credibility — Anthropomorphism: polynomial trends}} \\
linear & 0.96 [0.76, 1.15] & 9.74 (90.9) & < .001 & — \\
quadratic & −0.30 [−0.47, −0.13] & −3.55 (90.0) & < .001 & — \\
\multicolumn{5}{@{}l}{\textit{Credibility — Information accuracy: polynomial trends}} \\
linear & 0.37 [0.23, 0.51] & 5.26 (91.5) & < .001 & — \\
quadratic & −0.67 [−0.92, −0.42] & −5.33 (91.0) & < .001 & — \\
\end{longtable}}
\par{\footnotesize\textit{Note.} Marginal means of each factor are averaged over the levels of the other factor (primary models, Table 3). Linear and quadratic trends use orthogonal polynomial contrasts over the ordered levels Low–Medium–High. Contrasts for the manipulation checks and the IQS-5 robustness score are given in Table S5.\par}
\medskip

\printbibliography[title={References}]
}